\documentclass{article}
\usepackage[preprint]{neurips_2026}
\usepackage[utf8]{inputenc}
\usepackage[T1]{fontenc}
\usepackage{float}
\usepackage{hyperref}
\usepackage{url}
\usepackage{booktabs}
\usepackage{amsmath,amssymb}
\usepackage{graphicx}
\usepackage{tikz}
\usepackage{listings}
\usepackage{placeins}
\lstdefinestyle{casecode}{language=Python,basicstyle=\ttfamily\fontsize{6.6}{7.3}\selectfont,columns=fixed,basewidth=0.5em,keepspaces=true,showstringspaces=false,upquote=true,frame=single,framerule=0.6pt,rulecolor=\color[HTML]{666666},backgroundcolor=\color[HTML]{F7F8FA},framesep=3pt,xleftmargin=3.6pt,xrightmargin=3.6pt,aboveskip=6pt,belowskip=0pt,keywordstyle=\color[HTML]{0072B2},stringstyle=\color[HTML]{9C4A13},commentstyle=\color[HTML]{6A737D}\itshape}
\usepackage{microtype}
\usepackage{array}
\usepackage{algorithm}
\usepackage{algpseudocode}
\algrenewcommand{\textproc}[1]{\textnormal{#1}}
\algrenewcommand{\algorithmicrequire}{\textbf{Input}}
\algrenewcommand{\algorithmicensure}{\textbf{Output}}
\algrenewcommand{\alglinenumber}[1]{\scriptsize #1}
\makeatletter
\renewcommand{\fnum@figure}{\figurename~\thefigure}
\renewcommand{\fnum@table}{\tablename~\thetable}
\long\def\@makecaption#1#2{%
  \vskip\abovecaptionskip
  \sbox\@tempboxa{#1. #2}%
  \ifdim \wd\@tempboxa >\hsize
    #1. #2\par
  \else
    \global \@minipagefalse
    \hb@xt@\hsize{\hfil\box\@tempboxa\hfil}%
  \fi
  \vskip\belowcaptionskip}
\makeatother
\usepackage{pifont}

\title{Code as Orchestration: Self-Evolving Multi-Agent Collaboration through Executable Scripts}
\author{%
  Xuanwei Hu\textsuperscript{1,*} \quad
  Ziyin Qiu\textsuperscript{1,*} \quad
  Hanjun Wang\textsuperscript{1,*} \quad
  Rui Wang\textsuperscript{1,*} \quad
  Yiran Zhao\textsuperscript{1,*} \\
  Jing Kong\textsuperscript{2} \quad
  Yanchen Deng\textsuperscript{2} \quad
  Bo An\textsuperscript{2} \\[0.5em]
  \textsuperscript{1}Huazhong University of Science and Technology \\
  \textsuperscript{2}Nanyang Technological University \\[0.5em]
  {\footnotesize
    \texttt{huxuanwei@hust.edu.cn} \quad
    \texttt{yinziqiu666@gmail.com} \quad
    \texttt{wanghanjun@hust.edu.cn}
  } \\
  {\footnotesize
    \texttt{ruirui2006.02.08@gmail.com} \quad
    \texttt{yiranz624@gmail.com}
  } \\
  {\footnotesize
    \texttt{jing033@e.ntu.edu.sg} \quad
    \texttt{ycdeng@ntu.edu.sg} \quad
    \texttt{boan@ntu.edu.sg}
  }
}

\usepackage{graphicx}
\usepackage{booktabs}
\usepackage{tabularx}
\usepackage{array}
\usepackage{makecell}
\usepackage{xcolor}
\usepackage{enumitem}
\usepackage{url}
\usepackage{placeins} 
\usepackage{listings}
\usepackage[most]{tcolorbox}
\usepackage{algorithm}
\usepackage{algpseudocode}

\IfFileExists{CJKutf8.sty}{\usepackage{CJKutf8}\def\cosehascjk{1}}{}

\newcolumntype{L}{>{\raggedright\arraybackslash}X}
\newcolumntype{P}[1]{>{\raggedright\arraybackslash}p{#1}}
\newcommand{\apptablefont}{\small}
\newcommand{\appwidetablefont}{\footnotesize}
\newcommand{\apptablenote}[1]{\par\vspace{2pt}{\footnotesize\raggedright #1\par}}

\newcommand{\code}[1]{{\def\_{\textunderscore\allowbreak}\def\/{/\allowbreak}\texttt{#1}}}
\ifdefined\cosehascjk
  
\else
  
\fi

\lstdefinestyle{appprompt}{
  basicstyle=\ttfamily\scriptsize,
  breaklines=true,
  breakatwhitespace=true,
  columns=fullflexible,
  keepspaces=true,
  showstringspaces=false,
  upquote=true,
  aboveskip=0pt,
  belowskip=0pt,
}
\tcbset{
  appbox/.style={
    enhanced, breakable,
    colback=black!3, colframe=black!45,
    boxrule=0.4pt, arc=1.5pt,
    left=5pt, right=5pt, top=3pt, bottom=3pt,
    fonttitle=\bfseries\footnotesize,
    coltitle=black, colbacktitle=black!10,
    toptitle=1pt, bottomtitle=1pt,
    before skip=4pt, after skip=6pt,
  }
}
\newtcblisting{promptbox}[1]{appbox, listing only, title={#1},
  listing options={style=appprompt}}
\newtcolorbox{plainbox}[1]{appbox, title={#1}, fontupper=\footnotesize}

\begin{document}
\maketitle  

\begingroup
\renewcommand{\thefootnote}{\fnsymbol{footnote}}
\footnotetext[1]{These five authors contributed equally and are listed alphabetically by surname.}
\endgroup

\begin{abstract}
Solving complex tasks with multiple agents requires orchestration that explicitly specifies how agents interact and can be revised in response to execution feedback. Predefined workflows organize agent collaboration through explicit but fixed coordination rules, while runtime delegation allows adaptation but makes the overall control flow harder to inspect and validate in advance. Therefore, we introduce COS (Code as Orchestration System) , which expresses the coordination of each task as a script that specifies agent invocation, control flow, and information exchange and is executed directly by a runtime, making the orchestration interpretable and easier to revise. When the accumulated evidence does not support the candidate answer, COS diagnoses the failure from execution traces and regenerates the script, while a fact store carries reviewed findings across rounds. Each regeneration is thus explicit in the code and traceable to the diagnosed failure, with changes limited to the orchestration strategy. Evaluated on four benchmarks spanning deep research and scientific reasoning against ReAct, Frontier Agent, and DeepSeek Harness using the same base model, COS outperforms all three baselines on BrowseComp and FrontierScience-Research, reaching 89.65\% and 53.33\% and exceeding the strongest baselines by 2.37 and 21.67 percentage points, respectively.
\end{abstract}

\section{Introduction}
\label{sec:introduction}

Multi-agent systems extend the problem-solving capabilities of individual agents across complex tasks such as deep research~\citep{anthropic2025research}, software engineering~\citep{ICLR2025_39af4f2f}, and scientific reasoning~\citep{Gottweis_2026}.
Realizing this potential depends critically on effective orchestration, which governs task decomposition, agent coordination, and the exchange and integration of intermediate results.
Ineffective orchestration can lead to duplicated work and unnecessary computational overhead without corresponding performance gains~\citep{cemri2025multiagentllmsystemsfail}.


The expressiveness of orchestration policies and the ability to execute them faithfully both influence the performance of a multi-agent system.
Predefined workflows such as MetaGPT~\citep{ICLR2024_6507b115}, Conductor~\citep{microsoft2026conductor}, and Dify Workflows~\citep{dify2026workflows} organize agent interactions through fixed stages, dependencies, and routing rules, limiting their ability to adapt coordination to different tasks~\citep{xiang-etal-2026-llm}.
Graph-based methods, including GraphFlow~\citep{pmlr-v306-li26ig} and DeMAC~\citep{liu-etal-2025-demac}, construct or update task-specific workflows through graph structures.
For example, workflows represented as directed acyclic graphs (DAGs) cannot directly express cyclic control flow, such as revisiting an earlier agent after verification, without expanding the graph or introducing additional control logic~\citep{wang-etal-2025-anymac}.
Alternatively, LLM-driven orchestration, as explored in AnyMAC~\citep{wang-etal-2025-anymac}, Anthropic's multi-agent research system~\citep{anthropic2025research}, and Kimi's Agent Swarm~\citep{kimiteam2026kimik25visualagentic}, allows LLMs to select agents, delegate subtasks, and adjust coordination on the fly.
When LLMs make decisions at runtime, the workflow becomes harder to inspect and audit in advance.
For example, in a flight-booking task, an agent fabricated a passenger's date of birth instead of retrieving it through the required profile tool, deviating from the intended workflow~\citep{wang2026covenantnaturallanguageworkflowcompilation}.
Code-based orchestration instead represents agent invocation, branching, iteration, parallel execution, and information flow as executable programs, allowing the runtime to execute the specified control flow rather than relying on LLMs to interpret procedural instructions~\citep{ICLR2025_36b7acf6}. 
This representation makes orchestration logic inspectable and auditable, allowing the same program to be reused and executed across runs.

Recent work has explored the automatic generation and optimization of agentic workflows represented as code.
JIT-Agent~\citep{zhang2026jitagentscalingharnessintelligence} trains a specialized model to generate task-specific harness code covering planning, memory management, action execution, and tool orchestration, whereas COS focuses on orchestration scripts built on predefined agent roles, tools, and runtime interfaces.
Anthropic's Dynamic Workflows~\citep{anthropic2026dynamicworkflows} writes task-specific orchestration code over existing agent and tool interfaces but does not regenerate this code from execution feedback.
AFlow~\citep{zhang2025aflowautomatingagenticworkflow}, Meta-Harness~\citep{lee2026metaharnessendtoendoptimizationmodel}, and TTHE~\citep{nie2026tthetesttimeharnessevolution} evolve workflow or harness code with feedback from development tasks or test batches, so the evolved program serves a family of tasks rather than the task at hand.
A research task, however, changes its coordination needs during execution. When an unexpected dependency turns initially parallel searches into sequential verification, the script has to be revised within the task.

To address these challenges, we introduce COS\footnote{Code is available at \url{https://github.com/yiranz624/COS}.}, a code-based multi-agent orchestration framework that combines flexible agent coordination with reliable execution of explicitly defined control flow.
For each task, COS generates a script that specifies task decomposition, agent scheduling, and information flow, enabling agent coordination through explicit control logic.
After each execution round, COS assesses the candidate answer against task requirements using accumulated facts. When requirements remain unmet, it analyzes relevant execution traces to diagnose evidence or reasoning gaps and determine whether orchestration should be revised.
Guided by this diagnosis, COS regenerates the orchestration script when needed, restructuring agent assignments, dependencies, and control flow to address the identified gaps without inheriting the previous script's structure.
Throughout this process, a shared fact store preserves reviewed findings and makes them selectively accessible across agents and execution rounds, maintaining the continuity and traceability of task information as orchestration scripts evolve.

We make the following contributions.
\begin{itemize}
    \item We propose COS, a code-based multi-agent orchestration framework that generates task-specific executable scripts to flexibly organize agent collaboration through explicit control flow and information exchange.

    \item We introduce an intra-task self-evolution mechanism that diagnoses failures from execution feedback and regenerates the entire orchestration script to better address unmet task requirements, without ground-truth answers or model parameter updates.

    \item We design a shared fact store that maintains reviewed findings independently of changing orchestration scripts, enabling selective information reuse across agents and orchestration rounds.

    \item We evaluate COS on four benchmarks spanning deep research and scientific reasoning. With DeepSeek-V4.1-Flash as the shared backbone model, COS achieves the highest accuracy on BrowseComp and the highest success rate on FrontierScience-Research, exceeding the strongest baselines by 2.37 and 21.67 percentage points, respectively.
    
\end{itemize}

\section{Related Work}

\subsection{Multi-Agent Orchestration}

Existing multi-agent orchestration methods fall into three categories, namely predefined workflows, dynamic runtime delegation, and automatic orchestration design. Early frameworks organize agents through predefined interaction protocols. MetaGPT~\citep{ICLR2024_6507b115} encodes standard operating procedures into role prompts and lets agents exchange structured documents through a shared message pool. CAMEL~\citep{li2023camelcommunicativeagentsmind} uses inception prompting to assign two agents complementary user and assistant roles that converse until the task is complete. AutoGen~\citep{wu2023autogenenablingnextgenllm} provides conversable agents that developers compose into predefined patterns such as two-agent chats or group chats with a manager. Conductor~\citep{microsoft2026conductor} declares agents, inputs, outputs, and routing conditions in YAML, and uses Jinja2 expressions to determine transitions between agents, including feedback loops. Dify Workflows~\citep{dify2026workflows} connects configurable nodes into workflows, passing node outputs as downstream variables and routing execution through conditional branches defined over these variables. In predefined-workflow designs, developers specify interaction patterns in advance. In contrast, COS generates task-specific orchestration scripts that define task decomposition, agent invocation, and coordination without relying on fixed interaction patterns.

To respond to intermediate feedback, another line of work defers orchestration decisions to runtime. 
Puppeteer~\citep{dang2025multiagentcollaborationevolvingorchestration} trains a centralized orchestrator with reinforcement learning to select which agent acts next according to the evolving task state, using rewards that balance solution quality and computational cost.
AnyMAC~\citep{wang-etal-2025-anymac} decides the next agent role and selects relevant outputs from earlier steps as its context. AOrchestra~\citep{pmlr-v306-ruan26e} describes every subagent as a tuple of instruction, context, tools, and model, and its orchestrator fills in this tuple at each step to create a specialized executor on demand.
Magentic-One~\citep{fourney2024magenticonegeneralistmultiagentsolving} lets an orchestrator track facts, plans, and progress in two ledgers and replan when progress stalls.
Claude Code~\citep{anthropic2026claudecode} lets a lead agent spawn subagents that work in separate contexts and return their results.
Anthropic's multi-agent research system~\citep{anthropic2025research} uses a lead agent to delegate parallel searches and refine subsequent research based on returned findings. Kimi's Agent Swarm~\citep{kimiteam2026kimik25visualagentic} uses reinforcement learning to train an orchestrator to decompose tasks and schedule frozen subagents in parallel.
These methods use intermediate results to guide later orchestration.
However, relying on LLMs to make these decisions at runtime makes the overall control flow harder to inspect and validate before execution. In contrast, COS generates complete orchestration scripts that make control flow inspectable before execution, while the runtime directly executes the specified branching, iteration, and parallelism.

A third line of work trains a meta agent to construct multi-agent orchestration structures before execution. MAS-Architect~\citep{pmlr-v306-huang26by} uses a meta agent to design task-specific collaboration topologies and generate code to implement each agent’s behavior. MAS-Orchestra~\citep{pmlr-v306-ke26c} generates a complete task-specific multi-agent system by specifying subagent function calls. ARG-Designer~\citep{Li_2026} autoregressively generates a collaboration graph from a natural-language task query, selecting agent roles and communication links. ResMAS~\citep{Zhou_2026} uses a generator  to produce task-specific communication graphs, then optimizes each agent’s prompt based on its connections to improve resilience. However, these methods do not further adapt the generated orchestration to the current task based on execution feedback. COS instead regenerates its orchestration script when execution feedback reveals unresolved task requirements, allowing the collaboration strategy to incorporate the latest evidence gathered at runtime.

\subsection{Self-Evolution of Multi-Agent Systems}

Self-evolution methods revise the multi-agent system as a whole based on execution feedback. These methods fall into two categories, inter-task self-evolution and intra-task self-evolution~\citep{gao2026surveyselfevolvingagentswhat}. Inter-task self-evolution occurs between task completions, using accumulated experience to improve performance on future tasks. MASS~\citep{ICLR2026_1ab4e0e8} optimizes prompts and workflow topologies in alternating stages and scores each candidate on a validation set. In its dataset-level prompt-optimization setting, TextGrad~\citep{Yuksekgonul_2025} propagates natural-language feedback through compound AI systems in a backpropagation-like fashion, using LLM-generated critiques as textual gradients to optimize individual components such as agent prompts. These methods tune a configuration on a set of tasks and then apply it to new tasks, whereas COS revises the orchestration of each task using feedback from that task. 

Intra-task self-evolution uses feedback from ongoing execution to adapt the orchestration strategy to the current task. During task execution, MAS$^2$~\citep{ICLR2026_b8831817} employs a rectifier agent to monitor the execution state and modify the current multi-agent system configuration when an operation fails or resource consumption exceeds a budget, before resuming execution from the current state. AgentConductor~\citep{pmlr-v306-wang26fk} iteratively updates multi-agent interaction topologies within the same task based on code execution results and testing feedback. RHI~\citep{lee2026recursiveharnessselfimprovement} uses pairwise feedback on task outcomes from consecutive iterations to revise textual specifications of agent roles and coordination. EvoMAC~\citep{ICLR2025_39af4f2f} uses textual backpropagation of execution feedback to update agent prompts and collaboration workflows for each software development task. MASFly~\citep{liu2026masontheflyincontextstructuraladaptation} employs a watcher agent that uses prior failure experience to detect abnormal behaviors and trigger system reconfiguration. These methods revise agent prompts, role specifications, or interaction topologies. COS restricts its intra-task evolution to the orchestration script while roles, tools, and interfaces stay fixed, which keeps the evolution target focused and system behavior stable.

\subsection{Code-Based Self-Evolution}

Another line of work evolves agentic systems represented as code. ADAS~\citep{ICLR2025_36b7acf6} uses a meta agent to generate agent programs from an archive of previous designs and validation scores, adding evaluated candidates to guide further search. AFlow~\citep{zhang2025aflowautomatingagenticworkflow} uses MCTS to search over complete workflows. During the search, an LLM modifies prompts and code-defined control flow, while validation feedback guides further exploration. Meta-Harness~\citep{lee2026metaharnessendtoendoptimizationmodel} uses a coding agent to iteratively revise harness code by inspecting previous candidates, execution traces, and evaluation scores stored in a filesystem to guide the next iteration. JIT-Agent~\citep{zhang2026jitagentscalingharnessintelligence} trains a specialized model to generate task-specific harness code and evolves a reusable archive of harnesses using execution feedback across tasks. TTHE~\citep{nie2026tthetesttimeharnessevolution} generates candidate harness edits from execution traces and selects them using proxy feedback on unlabeled test batches. These methods combine code-based system representations with feedback-driven evolution, enabling agentic systems to improve by iteratively revising their executable implementations.

Recent recursive self-improvement systems go further and use code to revise the procedure that modifies the system itself. The Darwin Gödel Machine~\citep{ICLR2026_aa5f5e6e} keeps an archive of coding agents that edit their own codebases and retains each variant according to its benchmark score. The Huxley-Gödel Machine~\citep{ICLR2026_821d2021} observes that descendant performance measures the value of self-modifications and therefore guides the search with the aggregated performance of each agent's descendants. Hyperagents~\citep{zhang2026hyperagents} merge the task agent and the meta agent into a single editable program, so the improvement procedure itself can also be revised. Group-Evolving Agents~\citep{weng2026groupevolvingagentsopenendedselfimprovement} evolve a group of agents together, so that code changes discovered by one agent can be reused by the others. These systems evolve across tasks and select variants by benchmark scores. COS instead regenerates the complete orchestration script within a task when execution feedback reveals unresolved requirements, maintains a persistent record of task facts, and needs neither benchmark scores nor ground-truth answers. 

Table~\ref{tab:comparison} summarizes these distinctions. COS evolves without ground-truth answers or model parameter updates, while using code to specify agent coordination through branching, bounded iteration, and parallel execution. Persistent task memory is implemented through a shared FactStore that retains reviewed claims, supporting evidence, provenance, and conflict status independently of script changes, enabling selective reuse across agents and execution rounds.

\providecommand{\tabcheck}{\ensuremath{\checkmark}}
\providecommand{\tabcross}{\ensuremath{\times}}
\begin{table}[!htbp]
    \centering
    \caption{Comparison of representative agent orchestration and adaptation methods. Training-free denotes no model parameter updates, intra-task evolution denotes revising the plan, program, or system configuration from execution feedback while the task is being solved (iteration inside a fixed program does not count), and GT-free denotes adaptation without ground-truth answers. A dash indicates insufficient evidence.}
    \label{tab:comparison}
    \vspace{5pt}
    \resizebox{\linewidth}{!}{%
    \begin{tabular}{lccccc}
        \toprule
        \textbf{Method} &
        \begin{tabular}[c]{@{}c@{}}\textbf{Training-}\\\textbf{free}\end{tabular} &
        \begin{tabular}[c]{@{}c@{}}\textbf{Code-based}\\\textbf{control flow}\end{tabular} &
        \begin{tabular}[c]{@{}c@{}}\textbf{Intra-task}\\\textbf{evolution}\end{tabular} &
        \textbf{GT-free} &
        \begin{tabular}[c]{@{}c@{}}\textbf{Persistent}\\\textbf{task memory}\end{tabular} \\
        \midrule
        MAS-Orchestra (2026)     & \tabcross & \tabcross & \tabcross & \tabcross & \tabcross \\
        TextGrad (2025) & \tabcheck & \tabcross & \tabcross & \tabcross & \tabcross \\
        Magentic-One (2024)      & \tabcheck & \tabcross & \tabcheck & \tabcheck & \tabcheck \\
        RHI (2026)               & \tabcheck & \tabcross & \tabcheck & \tabcheck & \tabcross \\
        MAS$^2$ (2026)           & \tabcross & \tabcheck & \tabcheck & \tabcheck & \tabcross \\
        AgentConductor (2026)    & \tabcross & \tabcross & \tabcheck & -- & \tabcross \\
        Dynamic Workflows (2026) & \tabcheck & \tabcheck & -- & \tabcheck & -- \\
        AFlow (2025)             & \tabcheck & \tabcheck & \tabcross & \tabcross & \tabcross \\
        Meta-Harness (2026)      & \tabcheck & \tabcheck & \tabcross & \tabcross & \tabcross \\
        TTHE (2026)              & \tabcheck & \tabcheck & \tabcross & \tabcheck & \tabcross \\
        \midrule
        \textbf{COS (ours)}     & \tabcheck & \tabcheck & \tabcheck & \tabcheck & \tabcheck \\
        \bottomrule
    \end{tabular}%
    }
\end{table}

\FloatBarrier
\section{Method}
\label{sec:method}
The effectiveness of multi-agent collaboration depends not only on individual agent capabilities but also on whether the orchestration can flexibly express complex coordination patterns such as conditional branching, loops, parallelism, and dynamic dependencies without requiring ad-hoc extensions for each new scenario. Moreover, the most effective coordination strategy for a complex task can rarely be determined before execution.
 The orchestration must therefore adapt based on execution feedback while preserving and reusing information gained along the way.
 COS addresses these challenges by adopting code-based orchestration combined with intra-task self-evolution and shared fact management.

\subsection{System Overview}
\label{sec:overview}

\begin{figure}[t]
\centering
\includegraphics[width=\linewidth]{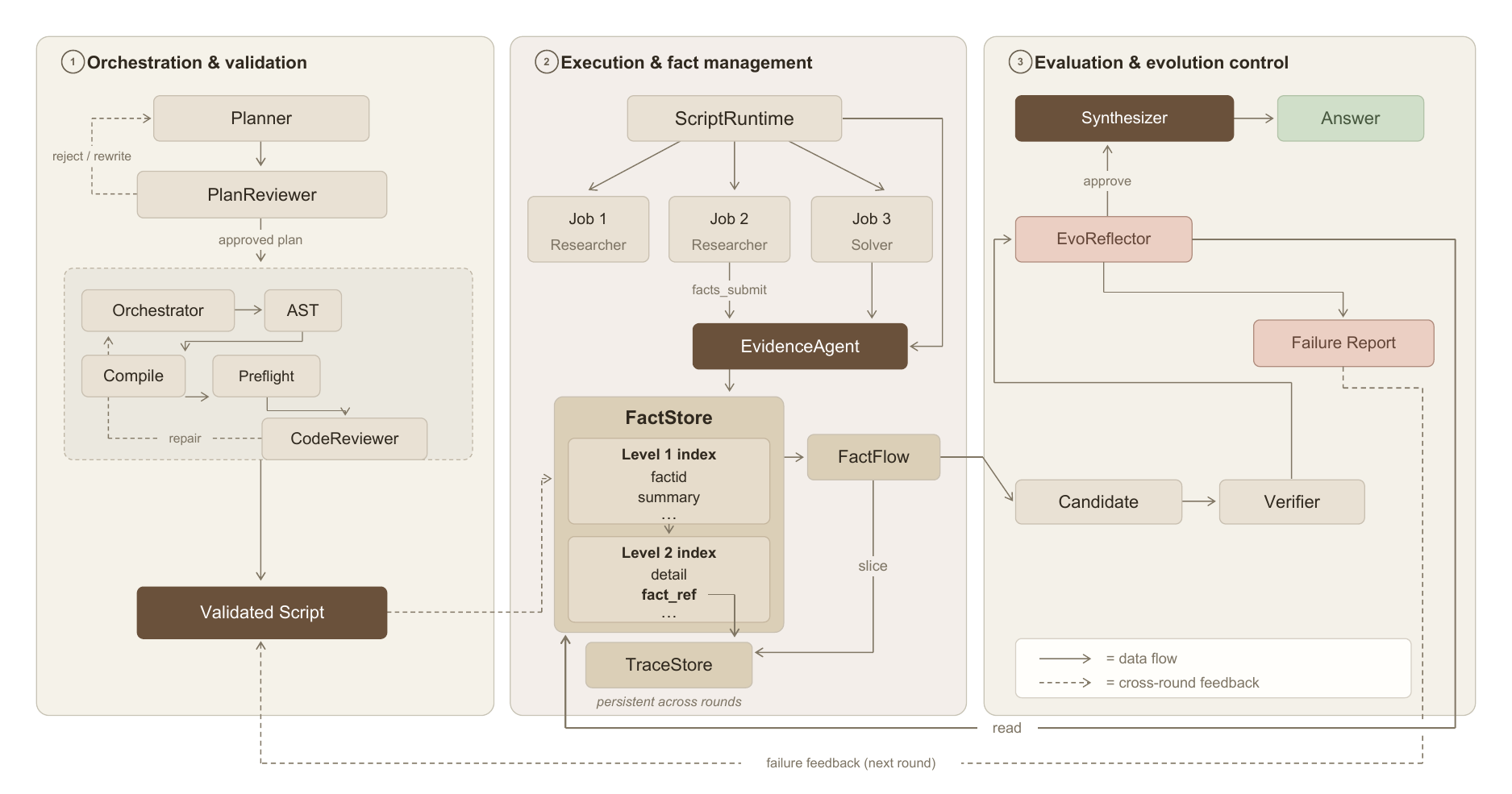}
\caption{COS framework. The Planner generates a plan, and the Orchestrator translates it into a validated orchestration script. The PlanReviewer and the CodeReviewer check the plan and the script, respectively. Agent execution maintains shared facts and traces. The EvoReflector assesses task completion and diagnoses failures when further orchestration is needed. The EvoReflector determines whether to approve the round through completion assessment.}
\label{fig:architecture}
\end{figure}

Given a task \(q\), a set of agent roles \(\mathcal{R}\), available tools \(\mathcal{T}\), and runtime interfaces \(\mathcal{I}\), collectively denoted by \(\mathcal{C}=(\mathcal{R},\mathcal{T},\mathcal{I})\), COS iteratively solves the task through executable orchestration scripts. The framework comprises three components (Figure~\ref{fig:architecture}).

\begin{itemize}
    \item \textbf{Code-Based Multi-Agent Orchestration.} The Planner generates a task-specific plan, which is independently reviewed by the PlanReviewer, after which the Orchestrator generates and validates an executable orchestration script before execution.
    
    \item \textbf{Execution and Shared Memory Management.} The \texttt{ScriptRuntime} executes the validated script, while \texttt{FactStore} maintains task-related facts, \texttt{TraceStore} records execution traces, and \texttt{FactFlow} records which agents access or reuse each fact during execution.
    
    \item \textbf{Intra-Task Self-Evolution.} The EvoReflector assesses task completion based on accumulated facts and diagnoses unresolved failures using execution traces, providing feedback for the next orchestration round when needed.
\end{itemize}

As summarized in Algorithm~\ref{alg:cos}, in round $k$, the Planner generates a natural-language plan $\pi^k$, which is reviewed before being translated into an executable orchestration script $P^k$. After code review, the \texttt{ScriptRuntime} executes $P^k$, producing a candidate answer $\hat{y}^k$, its verification result $v^k$, an execution trace $\tau^k$, updated facts $\mathcal{F}^k$, and an updated dependency graph $G^k$. The EvoReflector assesses whether the candidate answer is sufficiently supported by the facts frozen at the end of the round to satisfy the task, yielding constraint assessments $a^k$ and an approval decision $e^k$. If approved, a separate Synthesizer call outside the script generates the final answer. Otherwise, if another round is available, the system constructs a diagnostic bundle and retrieves relevant evidence from \texttt{FactStore} and \texttt{TraceStore}; the EvoReflector then generates a Failure Report $d^k$ to guide the next round. COS returns the final answer upon approval or a best-effort result when the maximum number of rounds $N_{\max}$ is reached. If no valid script is obtained within the allowed generation and validation attempts, COS invokes a fallback procedure to generate and return a best-effort final answer.

\begin{algorithm}[H]
\caption{COS Orchestration Execution and Self-Evolution}
\label{alg:cos}
\begin{algorithmic}[1]
\Require Task $q$, configuration $\mathcal{C}=(\mathcal{R},\mathcal{T},\mathcal{I})$,
maximum number of rounds $N_{\max}$, generation budget $\beta$, repair limit $K=3$
\Ensure An approved final answer or a best-effort final answer

\State $\mathcal{F}^0 \gets \varnothing,\; G^0 \gets \varnothing,\; d^0 \gets \varnothing$
\For{$k=1,\ldots,N_{\max}$}
    \State $(P^k,f^k) \gets \Call{GenerateAndValidate}{q,\mathcal{C},k,\beta,\mathcal{F}^{k-1},d^{k-1},K}$
    \Comment{Eqs.~\eqref{eq:planner}--\eqref{eq:codegen} for generation and Algorithm~\ref{alg:app-plan2code} for validation}
    \If{$P^k=\varnothing$}
        \State \Return $\Call{Fallback}{q,\mathcal{C},f^k}$
        \Comment{best-effort final answer after generation failure}
    \EndIf

    \State $(\hat{y}^k,v^k,\tau^k,\mathcal{F}^k,G^k)
    \gets
    \Call{ExecuteScript}{P^k,\mathcal{C},\mathcal{F}^{k-1},G^{k-1}}$
    \Comment{\texttt{ScriptRuntime}}

    \State Maintain shared facts and execution records according to Algorithm~\ref{alg:shared-fact-trace}

    \State $(a^k, e^k) \gets \operatorname{Assess}(q, \hat{y}^k, \mathcal{F}^k)$
\Comment{EvoReflector}

    \If{$e^k$}
        \State \Return $\Call{OutputFinalAnswer}{q,\hat{y}^k,\mathcal{F}^k}$
        \Comment{Synthesizer}
    \EndIf

    \If{$k < N_{\max}$ \textbf{and}
    $\bigl(\text{execution of } P^k
    \text{ failed}
    \lor e^k = 0\bigr)$}
        \State $B^k \gets
        \Call{BuildDiagnosticBundle}
        {q,\hat{y}^k,v^k,a^k,\mathcal{F}^k,\tau^k,G^k}$
        \State $\widetilde{\tau}^{k}
        \gets
        \Call{RetrieveFailureSlice}
        {B^k,\texttt{FactStore},\texttt{TraceStore}}$
        \State $d^k \gets
        \Call{GenerateFailureReport}
        {B^k,\widetilde{\tau}^{k}}$
        \Comment{EvoReflector}
    \EndIf
\EndFor

\State \Return $\Call{BestEffort}{q,\hat{y}^k,\mathcal{F}^k}$
\end{algorithmic}
\end{algorithm}


\subsection{Code-Based Multi-Agent Orchestration}
\label{sec:code}

COS generates an executable orchestration script
$P^k$ through a constrained two-stage process.
The Planner first produces a natural-language plan $\pi^k$.

\begin{equation}
\pi^k =
\text{Planner}
(q,\mathcal{C},\mathcal{F}^{k-1},d^{k-1}).
\label{eq:planner}
\end{equation}

The PlanReviewer checks the generated plan $\pi^k$ for task coverage,
role suitability, and dependency feasibility.
Once the plan is accepted, the Orchestrator translates $\pi^k$
into an executable orchestration script $P^k$.

\begin{equation}
P^k =
\text{Orchestrator}(q,\pi^k,\mathcal{C},\mathcal{F}^{k-1},d^{k-1}).
\label{eq:codegen}
\end{equation}

Specifically, \(\mathcal{C}\) provides a stable set of roles, tools, and invocation interfaces, while the orchestration script determines how
these roles are selected, composed, and invoked for each task. The script represents both control flow and data flow, specifying how agents coordinate and how information is passed and aggregated across calls. Both are unified through function calls, conditionals, bounded for loops, and concurrent calls, allowing the
orchestration to adapt subsequent execution based on intermediate results rather than follow a fixed
call sequence.

The generated script $P^k$ undergoes static analysis of its abstract syntax tree (AST), a simulated preflight run, and review by the CodeReviewer before the \texttt{ScriptRuntime} executes it. The runtime converts role calls into agent jobs, manages sequential and concurrent execution according to script-defined dependencies, and logs execution traces. The orchestration script and runtime traces capture intended and actual behavior, respectively, providing complementary information for failure diagnosis and orchestration policy revision. Details of plan review, code generation, and code review are provided in Appendices~\ref{app:prompt-planreviewer}--\ref{app:prompt-codereviewer}.

\subsection{Execution and Shared Memory Management}
\label{sec:shared-memory}

As orchestration scripts change, useful findings must remain accessible to subsequent agents and rounds. COS therefore maintains a shared fact store independently of the generated scripts, together with execution records that support failure diagnosis.

Let $\mathcal{F}$ denote the current fact state and $s$ a new submission containing a claim and its supporting evidence. Workers submit facts through \code{facts\_submit}, and the host forwards each submission to an EvidenceAgent, which reviews it against existing facts and proposes maintenance operations.
\begin{equation}
\Delta=\operatorname{EvidenceAgent}(s,\mathcal{F}),\qquad \mathcal{F}^{+}=\operatorname{Commit}(\mathcal{F},\Delta).
\label{eq:fact-maintenance}
\end{equation}
Here, $\Delta$ can add new findings, revise existing records, or remove unsupported claims. Each retained fact records its claim, evidence provenance, and status; unresolved conflicts remain explicit. Admission to $\mathcal{F}$ requires EvidenceAgent review of submitted evidence and existing records. The EvidenceAgent uses stored-fact queries, while workers obtain webpages and perform calculations. The host validates source and trace references against available records. The resulting state $\mathcal{F}^{k}$ persists beyond round $k$, allowing a newly generated script to build on earlier findings.

Agents access shared knowledge on demand through a compact fact index followed by retrieval of selected records. The index exposes summaries and statuses, while full records provide claims and supporting evidence. Algorithm~\ref{alg:shared-fact-trace} summarizes fact maintenance and reuse during script execution. Rejected submissions leave the fact state unchanged, and maintenance preserves the provenance and revision history of retained findings. At the end of each round, the host calls the EvidenceAgent once more to consolidate duplicates and review conflicts across the whole table.

\begingroup
\algrenewcommand{\algorithmicrequire}{\textbf{Input}}
\algrenewcommand{\algorithmicensure}{\textbf{Output}}
\begin{algorithm}[H]
\caption{Shared Fact Maintenance and Traceable Reuse}
\label{alg:shared-fact-trace}
\begin{algorithmic}[1]
\Require Script $P^k$, previous facts $\mathcal{F}^{k-1}$, previous dependency graph $G^{k-1}$
\Ensure Updated facts $\mathcal{F}^k$, round trace $\tau^k$, updated dependency graph $G^k$
\State $\mathcal{F}\gets\mathcal{F}^{k-1}$, $G\gets G^{k-1}$, $\tau\gets\emptyset$
\For{each observed event $h$ during execution of $P^k$}
    \State Record $h$ in $\tau$
    \If{$h=\mathrm{Submit}(s,j)$}
        \State Review supplied evidence and commit valid maintenance operations using Eq.~\eqref{eq:fact-maintenance}
        \State Record submission provenance and fact changes in $G$
    \ElsIf{$h=\mathrm{Retrieve}(u,j)$}
        \State $L \gets \Call{Index}{\mathcal{F}}$
        \State $\mathcal{F}_u \gets \Call{Query}{\mathcal{F},u,L}$
        \State Record access from retrieved facts $\mathcal{F}_u$ to job $j$ in $G$
        \State Return $\mathcal{F}_u$ to job $j$
    \Else
        \State Record dependencies in $G$ as defined in Eq.~\eqref{eq:fact-dependencies}
    \EndIf
\EndFor
\State Consolidate duplicates and conflicts in $\mathcal{F}$ with one more EvidenceAgent pass, recording changes in $G$
\State $(\mathcal{F}^k,\tau^k,G^k)\gets(\mathcal{F},\tau,G)$
\State \Return $\mathcal{F}^k,\tau^k,G^k$
\end{algorithmic}
\end{algorithm}
\endgroup

\texttt{FactStore} preserves reviewed findings, \texttt{TraceStore} records execution history, and \texttt{FactFlow} links facts to the jobs that submit, access, or transfer them. These relationships form an observable dependency graph.
\begin{equation}
G^k=(J_{\leq k}\cup \Phi_{\leq k},\ E_{\leq k}),
\label{eq:fact-dependencies}
\end{equation}
where $J_{\leq k}$ contains agent jobs through round $k$, $\Phi_{\leq k}$ contains every fact identifier committed through round $k$, including facts that were later deleted, and edges represent recorded job dependencies, fact production, access, transfer, deletion, and conflict relationships. The current state $\mathcal{F}^k$ maps retained identifiers in $\Phi_{\leq k}$ to fact records with active or disputed status; deleted identifiers remain in the history rather than the current state. Algorithm~\ref{alg:shared-fact-trace} details shared-memory handling within \textnormal{ExecuteScript} in Algorithm~\ref{alg:cos}. Its working variables $\mathcal{F}$ and $G$ are initialized from the previous round, while $\tau$ records the current round; their final values are $\mathcal{F}^k$, $G^k$, and $\tau^k$. Here, $j$ denotes a job, $u$ its information need, and $L$ the compact fact index; $\mathcal{I}$ in $\mathcal{C}$ continues to denote the runtime interfaces. When a round is not approved, this graph helps the failure-diagnosis stage of the EvoReflector locate the execution records associated with the unmet requirements. Recorded access identifies explicit fact reads and transfers. Appendix~\ref{app:facts} details fact maintenance, provenance tracking, and diagnostic retrieval.

\subsection{Intra-Task Self-Evolution}
\label{sec:evolution}

COS uses execution feedback to regenerate orchestration for the same unfinished task. Unlike retries governed by an existing script, regeneration can change task decomposition, agent assignments, and execution dependencies while retaining accumulated facts.

The EvoReflector assesses task completion after each round and performs failure diagnosis through a separate model call if the candidate is not approved and another round remains. After round $k$, assessment compares the candidate $\hat y^k$ with the task requirements using the frozen shared facts $\mathcal{F}^k$. It returns constraint-level judgments $a^k$ (satisfied, unsatisfied, or unknown) and an approval decision $e^k\in\{0,1\}$.

A round with $e^k=1$ proceeds to final synthesis. Within each round, the orchestration script requires an accepting Verifier verdict for the candidate. The verification result $v^k$ informs failure diagnosis through Eq.~\eqref{eq:failure-diagnosis}.

After approval, a separate Synthesizer call outside the script produces the final text from the candidate and supporting facts.

Algorithm~\ref{alg:app-plan2code} handles generation retries. Rejected plans are regenerated and invalid scripts are repaired under the accepted plan. If no valid script is obtained within the allowed generation and validation attempts, the host records a script-generation failure and invokes the fallback procedure to generate and return a best-effort final answer. An execution failure instead produces an incomplete proposal and a trace record; already committed facts remain available for diagnosis. The round cap or budget ends execution with a best-effort result. 

The EvoReflector first identifies unmet task requirements through completion assessment. If the round is not approved and another round is available, its diagnosis stage uses the assessment results and relevant execution traces to identify missing information, errors in reasoning, and coordination failures.
\begin{equation}
\begin{aligned}
B^k&=\operatorname{BuildDiagnosticBundle}(q,\hat y^k,v^k,a^k,\mathcal{F}^k,\tau^k,G^k),\\
\widetilde{\tau}^k&=\operatorname{RetrieveFailureSlice}(B^k,\texttt{FactStore},\texttt{TraceStore}),\\
d^k&=\operatorname{GenerateFailureReport}(B^k,\widetilde{\tau}^k).
\end{aligned}
\label{eq:failure-diagnosis}
\end{equation}
Here, $B^k$ is the diagnostic bundle constructed by the host, $\widetilde{\tau}^k$ contains the retrieved execution evidence, and \textnormal{GenerateFailureReport} denotes the EvoReflector diagnosis call in Algorithm~\ref{alg:cos}. The resulting Failure Report $d^k$ connects recommended changes to observed evidence, such as an unproductive search direction, a missing verification step, or a finding that failed to reach a downstream agent.

\begin{figure}[t]
\centering
\includegraphics[width=\linewidth]{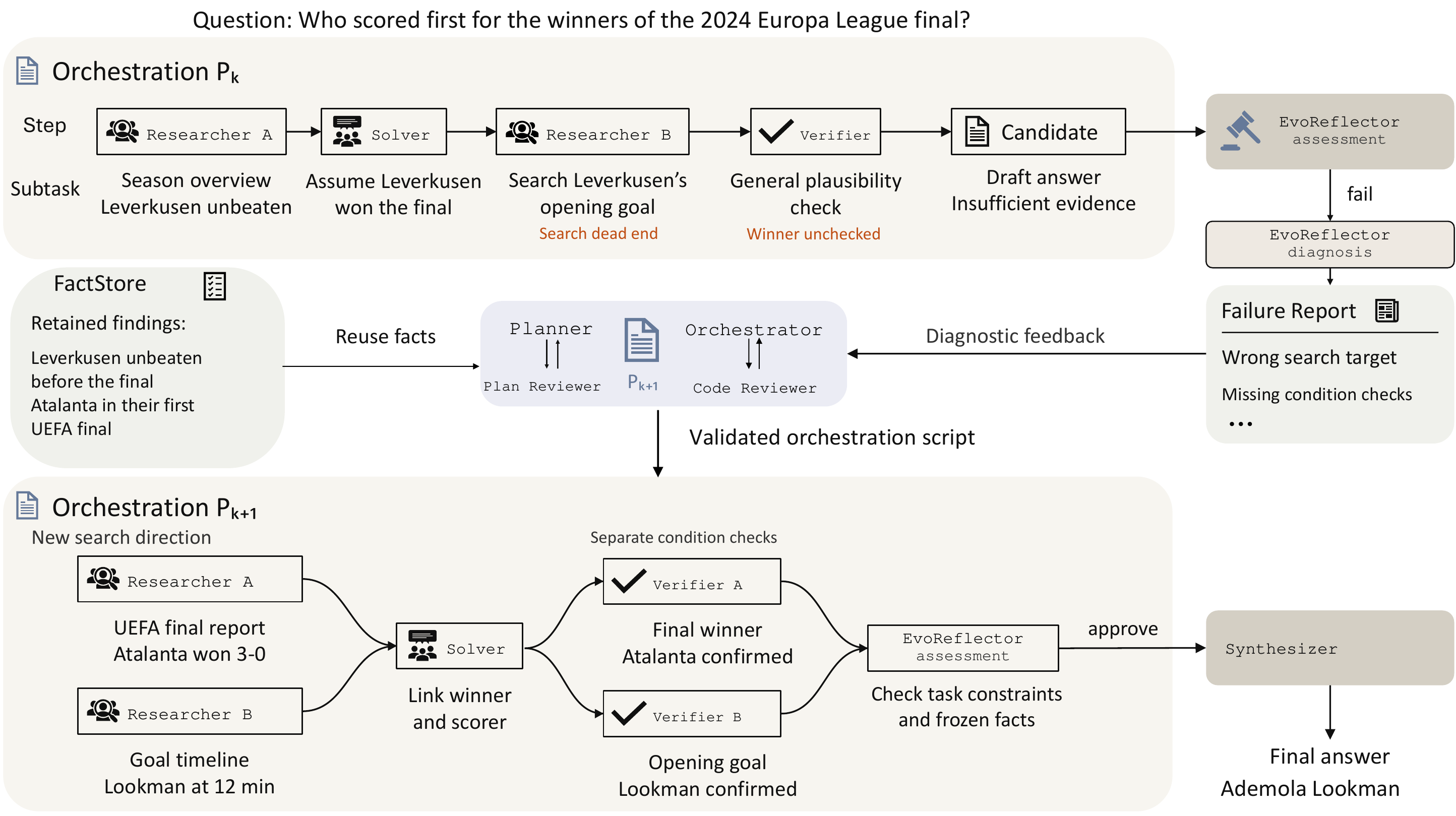}
\caption{Intra-task self-evolution. The Failure Report redirects an unproductive search and separates verification of different task conditions, while \texttt{FactStore} preserves findings across rounds. Final synthesis follows an approved round.}
\label{fig:evolution}
\end{figure}

If budget remains, the updated facts and the Failure Report drive the next plan and script through the generation and validation process in Section~\ref{sec:code}.
\begin{equation}
\begin{aligned}
\pi^{k+1}&=\text{Planner}(q,\mathcal{C},\mathcal{F}^{k},d^k),\\
P^{k+1}&=\text{Orchestrator}(q,\pi^{k+1},\mathcal{C},\mathcal{F}^{k},d^k).
\end{aligned}
\label{eq:program-regeneration}
\end{equation}
The next orchestration reorganizes collaboration around the remaining gaps without inheriting the previous script's structure. The roles, tools, and invocation interfaces in $\mathcal C$ remain fixed, while \texttt{FactStore} preserves evidence across script changes. Figure~\ref{fig:evolution} illustrates how this process redirects search and separates verification of different task conditions.

Evolution continues until a round is approved or the available budget is exhausted, in which case COS returns a best-effort answer with unresolved uncertainties. Appendices~\ref{app:prompt-evoreflector}--\ref{app:evolution-modes} describe the two EvoReflector stages and the cross-round evolution rules.

\section{Experiments}
\label{sec:experiments}
\subsection{Evaluation Setup}
\label{sec:setup}

We evaluate COS on four benchmarks spanning deep research and scientific reasoning. For deep research, we use BrowseComp~\citep{wei2025browsecompsimplechallengingbenchmark} to assess the ability to discover hard-to-find information through extensive web browsing, and xbench-DeepSearch-2510~\citep{chen2025xbenchtrackingagentsproductivity,xbench2025deepsearch2510} to evaluate complex search and information retrieval capabilities. FrontierScience~\citep{wang2026frontierscienceevaluatingaisability} evaluates scientific reasoning across two tracks, namely FrontierScience-Olympiad (FSO), which features olympiad-level problems in physics, chemistry, and biology, and FrontierScience-Research (FSR), which focuses on open-ended scientific research tasks. We report accuracy for BrowseComp, xbench-DeepSearch-2510, and FSO. For FSR, we adopt the official success-rate criterion, defined as the percentage of responses receiving at least 7 out of 10 rubric points.

We compare COS against three baselines, namely ReAct, Frontier Agent~\citep{an2026apodex11scalingagentic}, and DeepSeek Harness (DSH)~\citep{deepseek-harness2026}. ReAct employs a single agent that alternates between reasoning and tool use. For Frontier Agent, we adopt its official Agent Team mode, which coordinates multiple subagents through a central coordinator, rather than its single-agent mode. For DSH, we follow its official configuration. All methods, including COS and the three baselines, use DeepSeek-V4.1-Flash as the backbone model.

We set the round cap $N_{\max}$ to 3, so each task receives at most two self-evolution rounds after the initial round. All systems use the same tools on each benchmark. On BrowseComp and xbench-DeepSearch-2510, agents can search the web via Serper, retrieve webpages via Jina, and execute Python code via E2B. On FSO and FSR, web search and webpage retrieval are disabled, and Python execution remains available. Additional execution settings and evaluation details are provided in Appendix~\ref{app:exp}.

\subsection{Main Results}
\begin{figure}[t]
    \centering
\begin{tikzpicture}[x=1cm,y=0.032cm,font=\fontfamily{phv}\fontsize{5.6}{6.6}\selectfont]
\definecolor{radgray}{HTML}{8A8F98}\definecolor{radink}{HTML}{3A3F48}
\definecolor{radreact}{HTML}{F1B91C}\definecolor{raddsh}{HTML}{DE705A}
\definecolor{radfa}{HTML}{A6269D}\definecolor{radcos}{HTML}{5421A0}
\foreach \v in {0,20,40,60,80,100} {\draw[radgray!35,line width=0.3pt] (0,\v) -- (11.8,\v); \node[anchor=east,text=radgray,inner sep=1pt] at (0,\v) {\v};}
\draw[radgray,line width=0.4pt] (0,0) -- (11.8,0);
\foreach \g/\i/\v/\col in {0/0/73.93/radreact,0/1/80.33/raddsh,0/2/87.28/radfa,0/3/89.65/radcos,1/0/85.00/radreact,1/1/87.00/raddsh,1/2/87.00/radfa,1/3/87.00/radcos,2/0/23.33/radreact,2/1/31.67/raddsh,2/2/20.00/radfa,2/3/53.33/radcos,3/0/72.00/radreact,3/1/79.00/raddsh,3/2/74.00/radfa,3/3/78.00/radcos} {\pgfmathsetmacro\bx{0.35+\g*2.9+\i*0.6} \fill[\col] (\bx,0) rectangle ++(0.52,\v); \node[anchor=south,inner sep=0.8pt,text=radink,font=\fontfamily{phv}\fontsize{4.6}{5.4}\selectfont] at (\bx+0.26,\v) {\v};}
\foreach \g/\name in {0/BrowseComp,1/FSO,2/FSR,3/xbench-2510} {\node[anchor=north,text=radink,font=\fontfamily{phv}\bfseries\fontsize{6.2}{7}\selectfont] at (0.35+\g*2.9+1.16,-3) {\name};}
\foreach \i/\col/\name in {0/radreact/ReAct,1/raddsh/DSH,2/radfa/Frontier Agent,3/radcos/COS (ours)} {\fill[\col] (1.2+\i*2.6,112) rectangle ++(0.25,6); \node[anchor=west,text=radink] at (1.5+\i*2.6,115) {\name};}
\end{tikzpicture}
    \caption{Accuracy (success rate for FSR) of COS and the matched baselines on BrowseComp, FSO, FSR, and xbench-DeepSearch-2510 (xbench-2510). Values are taken from the matched-settings group in Table~\ref{tab:results}; FSR reports the success rate and the other benchmarks report accuracy.}
    \label{fig:benchmark-radar}
\end{figure}
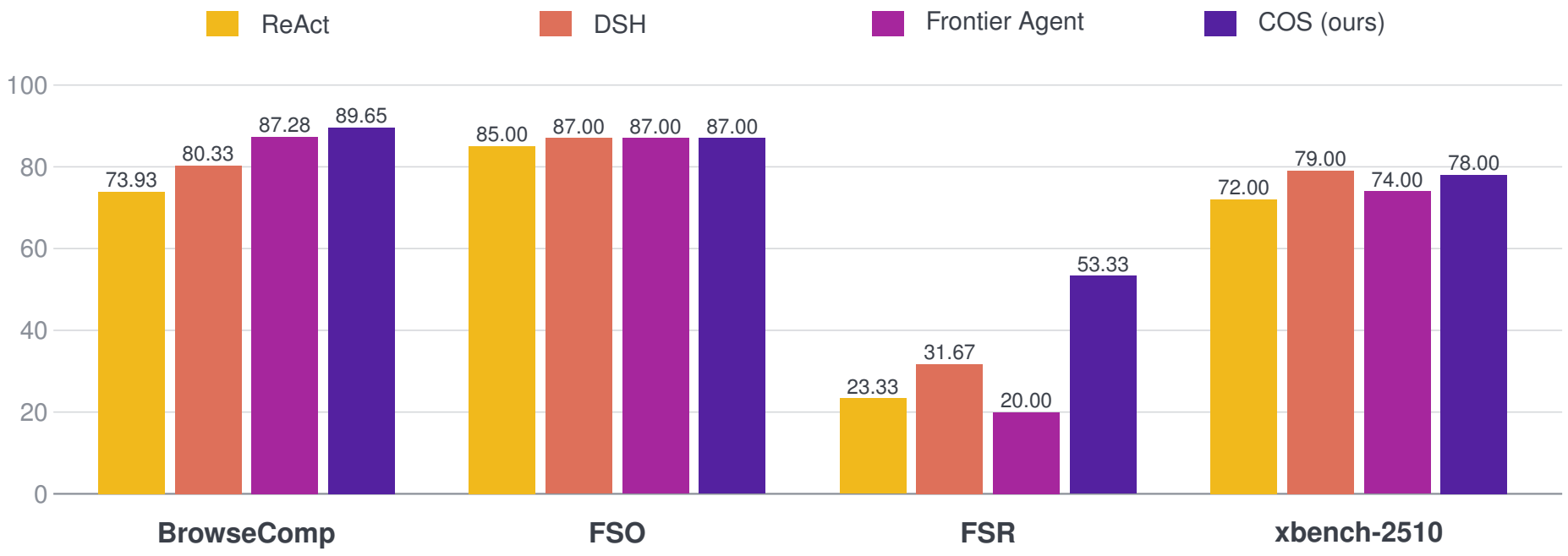

Under matched settings with DeepSeek-V4.1-Flash as the backbone,
COS achieves the highest accuracy among the selected baselines on
BrowseComp, the highest success rate on FSR, and ties for the highest accuracy on FSO
(Table~\ref{tab:results} and Figure~\ref{fig:benchmark-radar}).
On BrowseComp, COS reaches 89.65\% accuracy, exceeding
ReAct, DSH, and Frontier Agent by 15.72, 9.32, and 2.37
percentage points, respectively.
On xbench-DeepSearch-2510, COS achieves 78.00\% accuracy,
outperforming ReAct and Frontier Agent by 6.00 and 4.00
percentage points, respectively.
These results show that COS is consistently effective
across different web research settings and that
code-based orchestration supports structured multi-agent
coordination and effective integration of intermediate findings.

The largest improvements occur on the open-ended scientific research benchmark FSR, where COS achieves a success rate of 53.33\%, outperforming ReAct (23.33\%), DSH (31.67\%), and Frontier Agent (20.00\%) by 30.00, 21.67, and 33.33 percentage points, respectively. This score is also higher than the best publicly reported FSR score in Table~\ref{tab:results} (46.7\% for Apodex 1.0-H). On the scientific reasoning benchmark FSO, COS achieves 87.00\% accuracy, tying DSH and Frontier Agent and exceeding ReAct by 2.00 percentage points. COS thus achieves the strongest results on the scientific reasoning benchmarks, with its largest gains on open-ended research tasks.

\begin{table}[t]
\caption{Benchmark results (\%). FSO and FSR denote FrontierScience-Olympiad and FrontierScience-Research, and xbench-2510 denotes xbench-DeepSearch-2510. A dash indicates that no verified score is available. Scores of publicly reported systems are taken from their original reports. In our evaluation, all systems use DeepSeek-V4.1-Flash as the backbone. Bold marks the best score in each column within each group.}
\label{tab:results}
\centering
\small
\setlength{\tabcolsep}{3pt}
\renewcommand{\arraystretch}{1.12}
\begin{tabular*}{\linewidth}{@{\extracolsep{\fill}}>{\raggedright\arraybackslash}p{0.43\linewidth}rrrr@{}}
\toprule
System & BrowseComp & FSO & FSR & \shortstack{xbench\\2510} \\
\midrule
\multicolumn{5}{@{}l}{\textit{Publicly reported systems}} \\
Tongyi DeepResearch~\citep{tongyideepresearchteam2026tongyideepresearchtechnicalreport} & 43.4 & -- & -- & 55.0 \\
Gemini 3.1 Pro Preview~\citep{deepmind2026gemini31pro} & 85.9 & -- & -- & -- \\
MiroThinker-H1~\citep{miromindteam2026mirothinker17h1heavyduty} & 88.2 & 79.0 & -- & 72.0 \\
Marco DeepResearch~\citep{zhu2026marcodeepresearchunlockingefficient} & 31.4 & -- & -- & 42.0 \\
DeepSeek-V4-Pro (Max)~\citep{deepseek2026v4preview} & 83.4 & 76.0 & 13.3 & \textbf{90.0} \\
Kimi K2.6~\citep{moonshot2026kimik26} & 83.2 & 73.0 & 17.9 & \textbf{90.0} \\
Apodex 1.0-H~\citep{apodex2026v1} & 90.3 & \textbf{87.4} & 46.7 & -- \\
Agents-A1~\citep{bai2026scalinghorizonparametersreaching} & 75.5 & 79.0 & 40.0 & 86.0 \\
GPT-5.6 Sol~\citep{openai2026gpt56sol} & 90.4 & -- & -- & -- \\
GPT-6 Astra~\citep{openai2026gpt6astra} & \textbf{91.5} & -- & -- & -- \\
\midrule
\multicolumn{5}{@{}l}{\textit{Our evaluation under matched settings}} \\
DeepSeek Harness (DSH)~\citep{deepseek-harness2026} & 80.33 & 87.00 & 31.67 & 79.00 \\
Frontier Agent~\citep{an2026apodex11scalingagentic} & 87.28 & 87.00 & 20.00 & 74.00 \\
ReAct~\citep{yao2023reactsynergizingreasoningacting} & 73.93 & 85.00 & 23.33 & 72.00 \\
COS (ours) & 89.65 & 87.00 & \textbf{53.33} & 78.00 \\
\bottomrule
\end{tabular*}
\end{table}

\subsection{Analysis}
\label{sec:analysis}

\begin{figure}[t]
\centering
\includegraphics[width=0.75\linewidth]{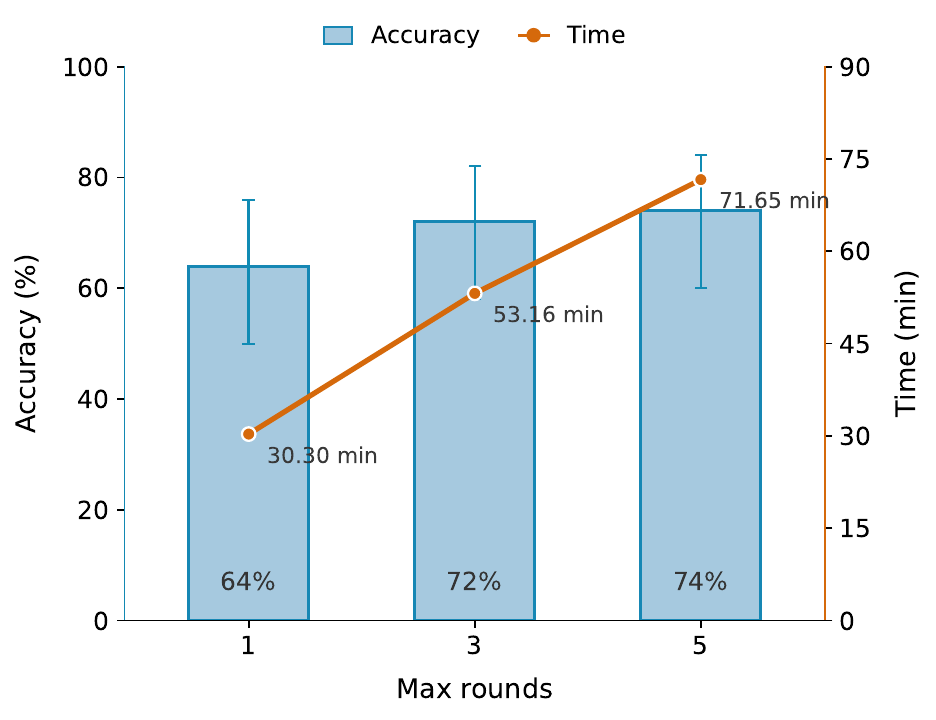}
\caption{Accuracy and method time per task as a function of the maximum number of orchestration rounds on the 50-question BrowseComp ablation set. Bars show accuracy (left axis), and the line shows mean method time per task in minutes (right axis). Error bars show 95\% Wilson confidence intervals for accuracy over the 50 questions.}
\label{fig:round_tradeoff}
\end{figure}

\begin{table}[t]
\centering
\caption{Accuracy and per-task cost under different round caps on the 50-question BrowseComp ablation set. Tokens and method time are means over the final valid attempt of each question (Appendix~\ref{app:resources}).}
\label{tab:round_cost}
\small
\begin{tabular}{cccc}
\toprule
Round cap & Accuracy & Tokens per task & Method time per task \\
\midrule
1 & 64.00\% & 2.60M & 30.30\,min \\
3 & 72.00\% & 4.51M & 53.16\,min \\
5 & 74.00\% & 5.88M & 71.65\,min \\
\bottomrule
\end{tabular}
\end{table}

\paragraph{Ablation Studies.}
We evaluate two ablations on the same 50 BrowseComp questions, with the same backbone model, judge, and configured tools in every condition (Appendix~\ref{app:ablation}). The round cap limits the total number of orchestration rounds, including the initial round. The second ablation varies the information or correctness feedback used for completion assessment and stopping.

Figure~\ref{fig:round_tradeoff} and Table~\ref{tab:round_cost} relate the round cap to accuracy and per-task cost. Raising the round cap from 1 to 3 increases accuracy from 64.00\% to 72.00\%, a gain of 8 percentage points. Extending the cap further to 5 yields 74.00\%, adding only 2 percentage points while increasing the mean method time per task from 53.16\,min to 71.65\,min and the mean tokens per task from 4.51M to 5.88M. The marginal return per million additional tokens drops from 4.2 to 1.5 percentage points across these two intervals, indicating diminishing returns as the round cap grows. Under the 5-round cap, tasks use 2.50 rounds on average. The 3-round cap used in the main experiments obtains 8 of the 10 percentage points gained by the 5-round cap, while using 4.51M rather than 5.88M tokens and 53.16 rather than 71.65 minutes per task.

Many tasks are resolved in a single round. Under the 3-round cap, 26 of 50 tasks were approved after the first round and only 16 required all three rounds (Table~\ref{tab:app-terminal} in Appendix~\ref{app:terminal}). Under the 5-round cap, 23 of 50 tasks finished in the first round and 12 used all five. In the default setting, a task terminates early once a round is approved.

\begin{table}[t]
\centering
\caption{Completion-assessment and stopping ablations on 50 BrowseComp questions. Evidence-Only uses the default assessment. Provided Script additionally supplies the current orchestration script to the assessment. Provided GT replaces the default approval rule with a ground-truth-derived correctness verdict; the ground truth itself is not shown to any agent. Implementation details are provided in Appendix~\ref{app:ablation}.}
\label{tab:solver_information}
\small
\setlength{\tabcolsep}{8pt}
\begin{tabular}{cc}
\toprule
Information Setting & Accuracy \\
\midrule
Provided Script $P^k$ & 68.00\% \\
Provided GT & \textbf{74.00\%} \\
Evidence-Only (Default) & 72.00\% \\
\bottomrule
\end{tabular}
\end{table}

Table~\ref{tab:solver_information} compares the default EvoReflector completion assessment with a script-informed variant and a ground-truth-assisted stopping variant. The default achieves 72.00\% accuracy, compared with 74.00\% when a separate correctness verdict directly routes the task to synthesis or failure reporting. Supplying the current orchestration script $P^k$ to the assessment instead yields 68.00\%.

\paragraph{Execution Analysis.}
To examine how additional rounds affect individual questions, we compare paired outcomes between the 1-round and 3-round caps on the same 50 questions. Of the 50 items, 28 are answered correctly under both caps and 10 under neither, while 8 change from incorrect to correct and 4 change in the opposite direction, for a net gain of 4 correct answers. Six of the 8 recovered questions are solved in the second or third round, so script regeneration recovered some tasks that a single round left unsolved.

Moving from one round to three raises the mean token consumption per task from 2.60M to 4.51M and the mean per-task method time by 1,372\,s, or 22.9\,min (Table~\ref{tab:app-resources} in Appendix~\ref{app:resources}). Across the 50 questions, LLM calls rise from 5,703 to 9,876 and tool calls from 10,758 to 18,213. The system therefore invests substantially more computation in exchange for the 8-percentage-point accuracy gain. The mean number of rounds actually used (1.80 under the 3-round cap) falls well below the cap because approved tasks stop early, so the additional resource consumption is concentrated on questions that were not approved in the first round.

\begin{figure}[t]
\centering
\begin{tikzpicture}[x=1pt,y=1pt,line width=0.6pt,line join=round,
  lbl/.style={font=\fontfamily{phv}\fontsize{6.5}{7.5}\selectfont,text=fsrink,inner sep=0pt},
  sml/.style={font=\fontfamily{phv}\fontsize{5.8}{7}\selectfont,text=fsrink,inner sep=0pt},
  ttl/.style={font=\fontfamily{phv}\fontsize{7}{8}\selectfont,text=fsrink,inner sep=0pt}]
\definecolor{fsrblue}{HTML}{0072B2}\definecolor{fsrlight}{HTML}{A6CBE3}\definecolor{fsrgray}{HTML}{666666}\definecolor{fsrbar}{HTML}{D9D9D9}\definecolor{fsrink}{HTML}{222222}
\path[use as bounding box] (0,0) rectangle (252.28,152);
\filldraw[fill=fsrblue,draw=fsrblue] (41.67,16) rectangle (63.67,44);
\filldraw[fill=fsrlight,draw=fsrblue] (41.67,44) rectangle (63.67,49.6);
\filldraw[fill=fsrbar,draw=fsrgray] (67.67,16) rectangle (89.67,32.8);
\node[lbl,anchor=base] at (52.67,52.6) {6/20};
\node[lbl,anchor=base,text=fsrgray] at (78.67,35.8) {3/20};
\node[lbl,anchor=base] at (65.67,6) {Physics};
\filldraw[fill=fsrblue,draw=fsrblue] (113,16) rectangle (135,83.2);
\filldraw[fill=fsrlight,draw=fsrblue] (113,83.2) rectangle (135,88.8);
\filldraw[fill=fsrbar,draw=fsrgray] (139,16) rectangle (161,60.8);
\node[lbl,anchor=base] at (124,91.8) {13/20};
\node[lbl,anchor=base,text=fsrgray] at (150,63.8) {8/20};
\node[lbl,anchor=base] at (137,6) {Chemistry};
\filldraw[fill=fsrblue,draw=fsrblue] (184.33,16) rectangle (206.33,72);
\filldraw[fill=fsrlight,draw=fsrblue] (184.33,72) rectangle (206.33,88.8);
\filldraw[fill=fsrbar,draw=fsrgray] (210.33,16) rectangle (232.33,32.8);
\node[lbl,anchor=base] at (195.33,91.8) {13/20};
\node[lbl,anchor=base,text=fsrgray] at (221.33,35.8) {3/20};
\node[lbl,anchor=base] at (208.33,6) {Biology};
\draw (30,16) -- (244,16);
\draw (30,128) -- (30,16);
\draw (27.5,16) -- (30,16); \node[lbl,anchor=base east] at (26,13.8) {0};
\draw (27.5,44) -- (30,44); \node[lbl,anchor=base east] at (26,41.8) {5};
\draw (27.5,72) -- (30,72); \node[lbl,anchor=base east] at (26,69.8) {10};
\draw (27.5,100) -- (30,100); \node[lbl,anchor=base east] at (26,97.8) {15};
\draw (27.5,128) -- (30,128); \node[lbl,anchor=base east] at (26,125.8) {20};
\node[ttl,anchor=base,rotate=90] at (14,72) {Questions passed};
\filldraw[fill=fsrblue,draw=fsrblue] (6,143) rectangle (16.4,147.5);
\node[sml,anchor=base west] at (19,143) {COS, solved in round 1};
\filldraw[fill=fsrlight,draw=fsrblue] (96.67,143) rectangle (107.07,147.5);
\node[sml,anchor=base west] at (109.67,143) {COS, solved after self-evolution};
\filldraw[fill=fsrbar,draw=fsrgray] (208.93,143) rectangle (219.33,147.5);
\node[sml,anchor=base west] at (221.93,143) {ReAct};
\end{tikzpicture}
\caption{Questions passed on FrontierScience-Research by scientific domain under matched settings. Each COS bar is divided into questions solved in the first orchestration round (dark) and questions solved only after self-evolution regenerated the orchestration script (light). Numbers above the bars give the passed questions out of all questions in each domain. A question is counted as passed when its rubric score reaches 7 out of 10.}
\label{fig:fsr_subject}
\end{figure}
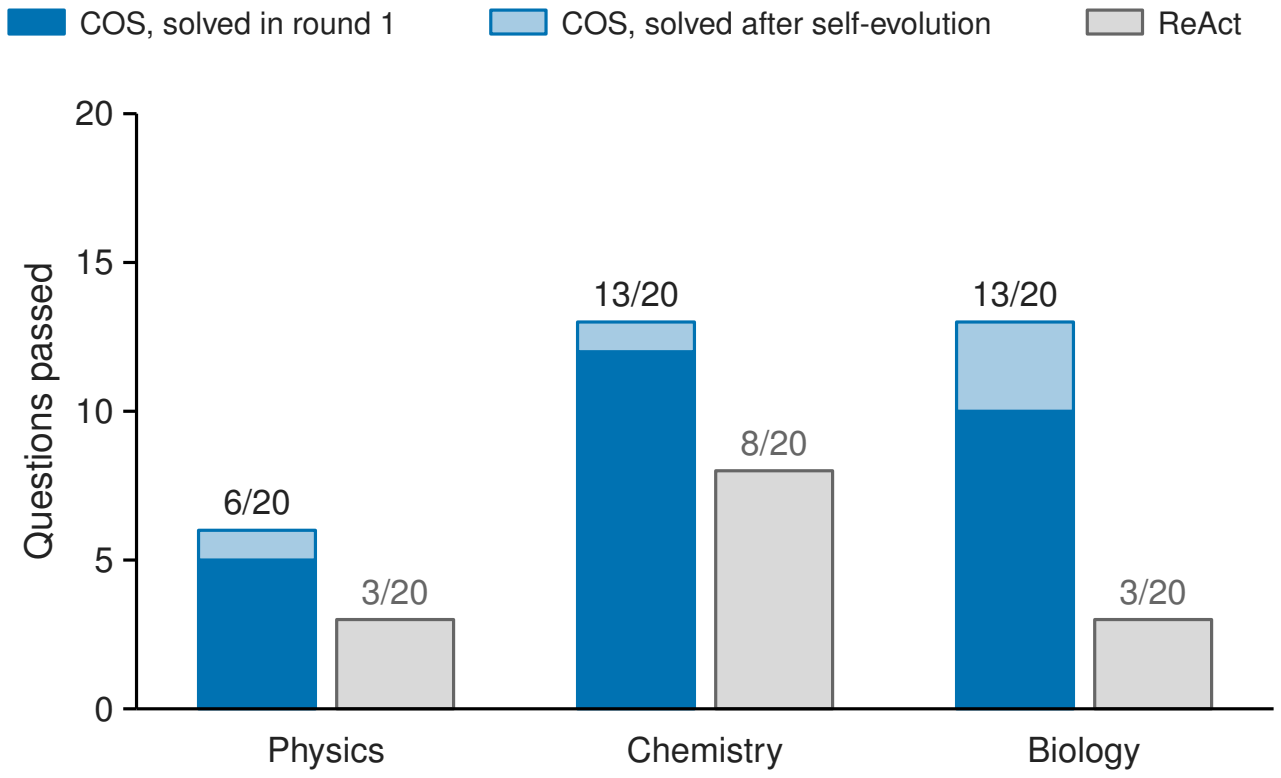

Figure~\ref{fig:fsr_subject} breaks down the FSR results by scientific domain. COS passes 32 of the 60 questions compared with 14 for ReAct, and it leads in every domain, with 6 versus 3 of 20 questions in physics, 13 versus 8 of 20 in chemistry, and 13 versus 3 of 20 in biology. Mean rubric scores follow the same ordering, rising from 3.15 to 4.65 in physics, from 5.43 to 6.84 in chemistry, and from 4.77 to 7.13 in biology. A paired comparison over the same questions shows that COS alone passes 20 questions while ReAct alone passes 2 (exact McNemar test, $p \approx 1.2 \times 10^{-4}$), so the improvement is spread across many questions. Of the 32 questions solved by COS, 27 are resolved in the first round and 5 are resolved only after the orchestration script is regenerated. These 5 questions come from the 15 that entered self-evolution, and in none of them did the first round produce an approved answer, because the generated script failed during execution, answer synthesis failed, or the EvoReflector did not approve the round. Three of the 5 recovered questions are in biology, which is also the domain with the largest margin over ReAct.

\paragraph{Case Study 1. Recovery from a Failed Script.}
Figure~\ref{fig:case1} follows an FSR biology question in which the first orchestration script fails before producing a candidate. The task asks why bis(monoacylglycero)phosphate (BMP) is elevated in brain and serum before treatment, why serum BMP falls after vancomycin therapy while brain BMP remains high, and which alternative methods should be used to investigate the patient. The Round~1 script decomposes the task and launches one Researcher for each of ten subproblems in parallel. One of these Researcher jobs returns output that remains unreadable after a repair attempt, so the script stops before the Solver and Verifier are called, after 15 jobs and 3.46M tokens. The EvoReflector assessment therefore receives an empty candidate and does not approve the round. The evidence gathered before the failure is nevertheless retained, and \texttt{FactStore} holds 49 active facts when Round~2 begins.

The regenerated script builds on these facts instead of repeating the broad search. A Decomposer produces a coverage checklist while a single Researcher checks only three weak links, namely direct evidence that treating an infection lowers circulating BMP, the time course of BMP turnover in serum and brain, and documented cases in which brain and serum BMP diverge. After one evidence maintenance step, the Solver writes the candidate and the Verifier accepts it on the first attempt. In the FSR runs, the EvoReflector assessment assigns an internal score out of 10 without access to reference answers or the official grading rubric, and this score alone determines approval, which is withheld for scores of 7 or below. This internal assessment is separate from the official rubric score used for benchmark success. Here it approves the round with a score of 8.7 after 8 jobs and 0.95M tokens, about one quarter of the tokens spent in Round~1; the official rubric score is 7.0 compared with 4.5 for ReAct. This case shows cross-round evidence retention and targeted search in the regenerated script.

\begin{figure}[!ht]
\centering
\definecolor{cs0072B2}{HTML}{0072B2}\definecolor{cs009E73}{HTML}{009E73}\definecolor{cs222222}{HTML}{222222}\definecolor{cs666666}{HTML}{666666}\definecolor{cs999999}{HTML}{999999}\definecolor{csBBBBBB}{HTML}{BBBBBB}\definecolor{csCC79A7}{HTML}{CC79A7}\definecolor{csD55E00}{HTML}{D55E00}\definecolor{csD9D9D9}{HTML}{D9D9D9}\definecolor{csDCEAF6}{HTML}{DCEAF6}\definecolor{csDDF1E8}{HTML}{DDF1E8}\definecolor{csEEEEEE}{HTML}{EEEEEE}\definecolor{csF2F7FB}{HTML}{F2F7FB}\definecolor{csF3E4EE}{HTML}{F3E4EE}\definecolor{csFBE9D9}{HTML}{FBE9D9}\definecolor{csFFFFFF}{HTML}{FFFFFF}
\begin{tikzpicture}[x=1pt,y=0.82pt,line cap=round,line join=round]
\path[use as bounding box] (0,0) rectangle (397,-150.5);
\node[anchor=base,inner sep=0pt,text=cs222222,font=\fontfamily{phv}\fontsize{6.8}{7.8}\selectfont\bfseries] at (93.75,-8) {Round 1};
\filldraw[fill=csF3E4EE,draw=csCC79A7,line width=0.6pt,rounded corners=2pt] (54.05,-15) rectangle (92.73,-28);
\node[anchor=base,inner sep=0pt,text=cs222222,font=\fontfamily{phv}\fontsize{5.6}{6.6}\selectfont] at (73.39,-23.9) {Decomposer};
\filldraw[fill=csEEEEEE,draw=cs666666,line width=0.6pt,rounded corners=2pt] (97.73,-15) rectangle (133.45,-28);
\node[anchor=base,inner sep=0pt,text=cs222222,font=\fontfamily{phv}\fontsize{5.6}{6.6}\selectfont] at (115.59,-23.9) {Fact read};
\draw[-stealth,draw=cs666666,line width=0.6pt] (93.75,-28.4) -- (93.75,-36.4);
\filldraw[fill=csFFFFFF,draw=csD55E00,line width=1pt,rounded corners=2pt] (38.79,-37) rectangle (148.71,-50);
\node[anchor=base,inner sep=0pt,text=cs222222,font=\fontfamily{phv}\fontsize{5.6}{6.6}\selectfont] at (93.75,-45.9) {Researcher $\times$10, one per subproblem};
\fill[csD55E00] (147.21,-38.5) circle (3.2pt);
\draw[white,line width=0.8pt] (145.71,-37) -- (148.71,-40) (145.71,-40) -- (148.71,-37);
\draw[-stealth,draw=cs666666,line width=0.6pt] (93.75,-50.4) -- (93.75,-58.4);
\filldraw[fill=csFFFFFF,draw=csBBBBBB,line width=0.6pt,rounded corners=2pt,dash pattern=on 1.6pt off 1.2pt] (59.57,-59) rectangle (127.93,-72);
\node[anchor=base,inner sep=0pt,text=cs999999,font=\fontfamily{phv}\fontsize{5.6}{6.6}\selectfont] at (93.75,-67.9) {Consolidate evidence};
\draw[-stealth,draw=cs666666,line width=0.6pt] (93.75,-72.4) -- (93.75,-80.4);
\filldraw[fill=csFFFFFF,draw=csBBBBBB,line width=0.6pt,rounded corners=2pt,dash pattern=on 1.6pt off 1.2pt] (61.47,-81) rectangle (88.28,-94);
\node[anchor=base,inner sep=0pt,text=cs999999,font=\fontfamily{phv}\fontsize{5.6}{6.6}\selectfont] at (74.88,-89.9) {Solver};
\filldraw[fill=csFFFFFF,draw=csBBBBBB,line width=0.6pt,rounded corners=2pt,dash pattern=on 1.6pt off 1.2pt] (93.28,-81) rectangle (126.03,-94);
\node[anchor=base,inner sep=0pt,text=cs999999,font=\fontfamily{phv}\fontsize{5.6}{6.6}\selectfont] at (109.65,-89.9) {Verifier};
\draw[-stealth,draw=cs666666,line width=0.6pt] (93.75,-94.4) -- (93.75,-102.4);
\filldraw[fill=csFFFFFF,draw=csD55E00,line width=0.8pt,rounded corners=2pt,dash pattern=on 2pt off 1.4pt] (4,-103) rectangle (183.5,-116);
\node[anchor=base,inner sep=0pt,text=cs222222,font=\fontfamily{phv}\fontsize{5.8}{6.8}\selectfont\bfseries] at (93.75,-111.9) {Researcher job 10 failed, no candidate};
\node[anchor=base,inner sep=0pt,text=cs666666,font=\fontfamily{phv}\fontsize{5.4}{6.4}\selectfont] at (93.75,-124.5) {15 jobs, 3.46M tokens};
\node[anchor=base,inner sep=0pt,text=cs222222,font=\fontfamily{phv}\fontsize{6.8}{7.8}\selectfont\bfseries] at (303.25,-8) {Round 2};
\filldraw[fill=csF3E4EE,draw=csCC79A7,line width=0.6pt,rounded corners=2pt] (229.42,-15) rectangle (291.85,-28);
\node[anchor=base,inner sep=0pt,text=cs222222,font=\fontfamily{phv}\fontsize{5.6}{6.6}\selectfont] at (260.63,-23.9) {Coverage checklist};
\filldraw[fill=csDCEAF6,draw=cs0072B2,line width=0.6pt,rounded corners=2pt] (296.85,-15) rectangle (377.08,-28);
\node[anchor=base,inner sep=0pt,text=cs222222,font=\fontfamily{phv}\fontsize{5.6}{6.6}\selectfont] at (336.96,-23.9) {Researcher, 3 weak links};
\draw[-stealth,draw=cs666666,line width=0.6pt] (303.25,-28.4) -- (303.25,-36.4);
\filldraw[fill=csEEEEEE,draw=cs666666,line width=0.6pt,rounded corners=2pt] (269.07,-37) rectangle (337.43,-50);
\node[anchor=base,inner sep=0pt,text=cs222222,font=\fontfamily{phv}\fontsize{5.6}{6.6}\selectfont] at (303.25,-45.9) {Evidence maintenance};
\draw[-stealth,draw=cs666666,line width=0.6pt] (303.25,-50.4) -- (303.25,-58.4);
\filldraw[fill=csDDF1E8,draw=cs009E73,line width=0.6pt,rounded corners=2pt] (289.85,-59) rectangle (316.65,-72);
\node[anchor=base,inner sep=0pt,text=cs222222,font=\fontfamily{phv}\fontsize{5.6}{6.6}\selectfont] at (303.25,-67.9) {Solver};
\draw[-stealth,draw=cs666666,line width=0.6pt] (303.25,-72.4) -- (303.25,-80.4);
\filldraw[fill=csFBE9D9,draw=csD55E00,line width=0.6pt,rounded corners=2pt] (286.88,-81) rectangle (319.62,-94);
\node[anchor=base,inner sep=0pt,text=cs222222,font=\fontfamily{phv}\fontsize{5.6}{6.6}\selectfont] at (303.25,-89.9) {Verifier};
\fill[cs009E73] (318.12,-82.5) circle (3.2pt);
\draw[white,line width=0.8pt] (316.52,-82.5) -- (317.72,-83.8) -- (319.82,-81.2);
\draw[-stealth,draw=cs666666,line width=0.6pt] (303.25,-94.4) -- (303.25,-102.4);
\filldraw[fill=csDDF1E8,draw=cs009E73,line width=0.8pt,rounded corners=2pt] (213.5,-103) rectangle (393,-116);
\node[anchor=base,inner sep=0pt,text=cs222222,font=\fontfamily{phv}\fontsize{5.8}{6.8}\selectfont\bfseries] at (303.25,-111.9) {EvoReflector $\rightarrow$ synthesize (8.7)};
\node[anchor=base,inner sep=0pt,text=cs666666,font=\fontfamily{phv}\fontsize{5.4}{6.4}\selectfont] at (303.25,-124.5) {8 jobs, 0.95M tokens};
\draw[draw=csD9D9D9,line width=0.6pt,dash pattern=on 2pt off 2pt] (198.5,-4) -- (198.5,-125.5);
\draw[draw=cs0072B2,line width=0.5pt,dash pattern=on 1.4pt off 1.2pt] (93.75,-126.5) -- (93.75,-132.7);
\draw[draw=cs0072B2,line width=0.5pt,dash pattern=on 1.4pt off 1.2pt] (303.25,-126.5) -- (303.25,-132.7);
\filldraw[fill=csF2F7FB,draw=cs0072B2,line width=0.6pt,rounded corners=2pt] (0.5,-133.5) rectangle (396.5,-148.5);
\node[anchor=base west,inner sep=0pt,text=cs0072B2,font=\fontfamily{phv}\fontsize{5.8}{6.8}\selectfont\bfseries] at (6,-143.1) {\texttt{FactStore}};
\node[anchor=base,inner sep=0pt,text=cs222222,font=\fontfamily{phv}\fontsize{5.4}{6.4}\selectfont] at (198.5,-143.1) {49 facts from the failed round carried over};
\end{tikzpicture}
\begin{lstlisting}[style=casecode]
# Round 1 launches one researcher for every decomposed subproblem
subproblems, initial_facts = await ctx.parallel(
    ctx.call("decomposer", decomposer_instruction, key="stage1:decompose"),
    ctx.call("evidence_storesubagent", initial_store_instruction, key="stage1:fact-read"))
research_results = await ctx.map(research_subproblem, list(enumerate(subproblems)))
# researcher job 10 returns unreadable JSON after one repair, and the round aborts

# Round 2 reuses stored facts and researches only three weak links
checklist, research_findings = await ctx.parallel(
    ctx.call("decomposer", decomposer_instruction,
             key="stage1:decomposer:coverage-checklist"),
    ctx.call("researcher", researcher_instruction,
             key="stage1:researcher:targeted-gap-check"))
maintenance = await ctx.call("evidence_storesubagent", maintenance_instruction,
                             key="stage2:evidence:maintenance")
candidate = await ctx.call("solver", solver_instruction, key="stage3:solver:candidate")
for attempt in range(3):
    verify_instruction = (... + str(candidate) + ...)   # exact current candidate
    verdict = await ctx.call("verifier", verify_instruction,
                             key=f"stage4:verify:{attempt}:candidate")
    if verdict.get("accepted"):
        break
    if attempt < 2:   # revise the rejected candidate with the Verifier critique
        candidate = await ctx.call("solver", revise_instruction,
                                   key=f"stage4:revise:{attempt}:candidate")
\end{lstlisting}
\caption{Case Study 1 on a FrontierScience-Research biology question. The diagram shows the orchestration script generated in each round, with node colors marking agent roles, a cross marking the failed Researcher job, dashed nodes marking calls that were never reached, and a check mark marking the accepting Verifier. Job counts include the EvoReflector assessment and reporting jobs. The boxed code gives the core of the two generated scripts with instruction strings omitted. In these FSR runs, scripts could also call the EvidenceAgent directly through its runtime role \code{evidence\_storesubagent}.}
\label{fig:case1}
\end{figure}

\paragraph{Case Study 2. Script Regeneration and Fact Preservation.}
Figure~\ref{fig:case2} and Appendix~\ref{app:case} trace Question~49 through two complete rounds. The task requires identifying a specific mourning duration mentioned in a blog post, connected through a chain of constraints involving a poet, a creative writing piece, and the blogger's professional background. Round~1 deploys three Researchers (two parallel, one join), a Synthesizer, two Solver calls, and two Verifier calls; with generation, fact maintenance, and terminal evaluation, the round uses 12 jobs, 3.17M tokens, 146 LLM calls, 346 tool calls, and 2,652.6\,s of job time. Although the Verifier's execution trace contains the target answer (``11 months'') and promising identity leads, these findings are never submitted to \texttt{FactStore}. When the EvoReflector assesses the question against seven constraints, \texttt{FactStore} at revision~1 contains only a single exclusion fact, so it does not approve the round and synthesis is withheld.

During failure diagnosis, the EvoReflector recommends a local refinement of the existing strategy, which leads to a structurally simplified Round~2 in which two parallel Researchers feed the Solver directly, without the join Researcher or the intermediate Synthesizer. This script uses approximately one ninth of Round~1's tokens (0.34M versus 3.17M) and one sixth of its total job time (448.7\,s versus 2,652.6\,s), while adding two new facts and retaining the first-round exclusion fact at \texttt{FactStore} revision~4 (Table~\ref{tab:app-q49} in Appendix~\ref{app:case}). The round is then approved. Two aspects of this case merit attention. First, fresh script regeneration produces a more efficient coordination structure by discarding the intermediate aggregation steps that did not contribute to fact submission in Round~1. Second, \texttt{FactStore} carries the exclusion fact across the round boundary, which allows the second-round Researchers to avoid a search path already known to be unproductive. The code in Figure~\ref{fig:case2} shows how this transfer is implemented, since the regenerated script writes the identifier of the stored exclusion fact into the instructions of Researcher~A, the Solver, and the Verifier and passes the Round~1 leads to both Researchers as unverified starting points.

\begin{figure}[!ht]
\centering
\definecolor{cs0072B2}{HTML}{0072B2}\definecolor{cs009E73}{HTML}{009E73}\definecolor{cs222222}{HTML}{222222}\definecolor{cs666666}{HTML}{666666}\definecolor{csCC79A7}{HTML}{CC79A7}\definecolor{csD55E00}{HTML}{D55E00}\definecolor{csD9D9D9}{HTML}{D9D9D9}\definecolor{csDCEAF6}{HTML}{DCEAF6}\definecolor{csDDF1E8}{HTML}{DDF1E8}\definecolor{csF2F7FB}{HTML}{F2F7FB}\definecolor{csF3E4EE}{HTML}{F3E4EE}\definecolor{csFBE9D9}{HTML}{FBE9D9}
\begin{tikzpicture}[x=1pt,y=0.82pt,line cap=round,line join=round]
\path[use as bounding box] (0,0) rectangle (397,-150.5);
\node[anchor=base,inner sep=0pt,text=cs222222,font=\fontfamily{phv}\fontsize{6.8}{7.8}\selectfont\bfseries] at (93.75,-8) {Round 1};
\filldraw[fill=csDCEAF6,draw=cs0072B2,line width=0.6pt,rounded corners=2pt] (16.95,-15) rectangle (91.25,-28);
\node[anchor=base,inner sep=0pt,text=cs222222,font=\fontfamily{phv}\fontsize{5.6}{6.6}\selectfont] at (54.1,-23.9) {Researcher, poet chain};
\filldraw[fill=csDCEAF6,draw=cs0072B2,line width=0.6pt,rounded corners=2pt] (96.25,-15) rectangle (170.55,-28);
\node[anchor=base,inner sep=0pt,text=cs222222,font=\fontfamily{phv}\fontsize{5.6}{6.6}\selectfont] at (133.4,-23.9) {Researcher, blog chain};
\draw[-stealth,draw=cs666666,line width=0.6pt] (93.75,-28.4) -- (93.75,-36.4);
\filldraw[fill=csDCEAF6,draw=cs0072B2,line width=0.6pt,rounded corners=2pt] (55.12,-37) rectangle (132.38,-50);
\node[anchor=base,inner sep=0pt,text=cs222222,font=\fontfamily{phv}\fontsize{5.6}{6.6}\selectfont] at (93.75,-45.9) {Researcher, join chains};
\draw[-stealth,draw=cs666666,line width=0.6pt] (93.75,-50.4) -- (93.75,-58.4);
\filldraw[fill=csF3E4EE,draw=csCC79A7,line width=0.6pt,rounded corners=2pt] (72.93,-59) rectangle (114.57,-72);
\node[anchor=base,inner sep=0pt,text=cs222222,font=\fontfamily{phv}\fontsize{5.6}{6.6}\selectfont] at (93.75,-67.9) {Synthesizer};
\draw[-stealth,draw=cs666666,line width=0.6pt] (93.75,-72.4) -- (93.75,-80.4);
\filldraw[fill=csDDF1E8,draw=cs009E73,line width=0.6pt,rounded corners=2pt] (52.57,-81) rectangle (88.28,-94);
\node[anchor=base,inner sep=0pt,text=cs222222,font=\fontfamily{phv}\fontsize{5.6}{6.6}\selectfont] at (70.43,-89.9) {Solver $\times$2};
\filldraw[fill=csFBE9D9,draw=csD55E00,line width=0.6pt,rounded corners=2pt] (93.28,-81) rectangle (134.93,-94);
\node[anchor=base,inner sep=0pt,text=cs222222,font=\fontfamily{phv}\fontsize{5.6}{6.6}\selectfont] at (114.11,-89.9) {Verifier $\times$2};
\draw[-stealth,draw=cs666666,line width=0.6pt] (93.75,-94.4) -- (93.75,-102.4);
\filldraw[fill=csFBE9D9,draw=csD55E00,line width=0.8pt,rounded corners=2pt] (4,-103) rectangle (183.5,-116);
\node[anchor=base,inner sep=0pt,text=cs222222,font=\fontfamily{phv}\fontsize{5.8}{6.8}\selectfont\bfseries] at (93.75,-111.9) {EvoReflector $\rightarrow$ another round, candidate incomplete};
\node[anchor=base,inner sep=0pt,text=cs666666,font=\fontfamily{phv}\fontsize{5.4}{6.4}\selectfont] at (93.75,-124.5) {12 jobs, 3.17M tokens};
\node[anchor=base,inner sep=0pt,text=cs222222,font=\fontfamily{phv}\fontsize{6.8}{7.8}\selectfont\bfseries] at (303.25,-8) {Round 2};
\filldraw[fill=csDCEAF6,draw=cs0072B2,line width=0.6pt,rounded corners=2pt] (216.07,-15) rectangle (311.14,-28);
\node[anchor=base,inner sep=0pt,text=cs222222,font=\fontfamily{phv}\fontsize{5.6}{6.6}\selectfont] at (263.6,-23.9) {Researcher A, post and months};
\filldraw[fill=csDCEAF6,draw=cs0072B2,line width=0.6pt,rounded corners=2pt] (316.14,-15) rectangle (390.43,-28);
\node[anchor=base,inner sep=0pt,text=cs222222,font=\fontfamily{phv}\fontsize{5.6}{6.6}\selectfont] at (353.29,-23.9) {Researcher B, identity};
\draw[-stealth,draw=cs666666,line width=0.6pt] (303.25,-28.4) -- (303.25,-36.4);
\filldraw[fill=csDDF1E8,draw=cs009E73,line width=0.6pt,rounded corners=2pt] (289.85,-37) rectangle (316.65,-50);
\node[anchor=base,inner sep=0pt,text=cs222222,font=\fontfamily{phv}\fontsize{5.6}{6.6}\selectfont] at (303.25,-45.9) {Solver};
\draw[-stealth,draw=cs666666,line width=0.6pt] (303.25,-50.4) -- (303.25,-58.4);
\filldraw[fill=csFBE9D9,draw=csD55E00,line width=0.6pt,rounded corners=2pt] (286.88,-59) rectangle (319.62,-72);
\node[anchor=base,inner sep=0pt,text=cs222222,font=\fontfamily{phv}\fontsize{5.6}{6.6}\selectfont] at (303.25,-67.9) {Verifier};
\fill[cs009E73] (318.12,-60.5) circle (3.2pt);
\draw[white,line width=0.8pt] (316.52,-60.5) -- (317.72,-61.8) -- (319.82,-59.2);
\draw[-stealth,draw=cs666666,line width=0.6pt] (303.25,-72.4) -- (303.25,-80.4);
\filldraw[fill=csDDF1E8,draw=cs009E73,line width=0.8pt,rounded corners=2pt] (213.5,-81) rectangle (393,-94);
\node[anchor=base,inner sep=0pt,text=cs222222,font=\fontfamily{phv}\fontsize{5.8}{6.8}\selectfont\bfseries] at (303.25,-89.9) {EvoReflector $\rightarrow$ synthesize};
\node[anchor=base,inner sep=0pt,text=cs666666,font=\fontfamily{phv}\fontsize{5.4}{6.4}\selectfont] at (303.25,-102.5) {10 jobs, 0.34M tokens};
\draw[draw=csD9D9D9,line width=0.6pt,dash pattern=on 2pt off 2pt] (198.5,-4) -- (198.5,-125.5);
\draw[draw=cs0072B2,line width=0.5pt,dash pattern=on 1.4pt off 1.2pt] (93.75,-126.5) -- (93.75,-132.7);
\draw[draw=cs0072B2,line width=0.5pt,dash pattern=on 1.4pt off 1.2pt] (303.25,-126.5) -- (303.25,-132.7);
\filldraw[fill=csF2F7FB,draw=cs0072B2,line width=0.6pt,rounded corners=2pt] (0.5,-133.5) rectangle (396.5,-148.5);
\node[anchor=base west,inner sep=0pt,text=cs0072B2,font=\fontfamily{phv}\fontsize{5.8}{6.8}\selectfont\bfseries] at (6,-143.1) {\texttt{FactStore}};
\node[anchor=base,inner sep=0pt,text=cs222222,font=\fontfamily{phv}\fontsize{5.4}{6.4}\selectfont] at (198.5,-143.1) {Exclusion fact kept, revision 1 to 4};
\end{tikzpicture}
\begin{lstlisting}[style=casecode]
# Round 1 runs two discovery chains, a join researcher and an intermediate synthesizer
stage1 = await ctx.parallel(
    ctx.call("researcher", instr_poet, key="stage1:poet-and-piece"),
    ctx.call("researcher", instr_blog, key="stage1:blog-and-author"))
join_result = await ctx.call("researcher", join_instr, key="stage2:locate-target-post")
evidence_brief = await ctx.call("synthesizer", synth_instr, key="stage3:evidence-brief")
candidate = await ctx.call("solver", solve_instr, key="stage4:candidate")
verdict = await ctx.call("verifier", verify_instr_1, key="stage5:verify:candidate")
if verdict.get("accepted") is not True:   # one critique-guided revision
    refined_candidate = await ctx.call("solver", refine_instr,
                                       key="stage4:refined-candidate")
    refined_verdict = await ctx.call("verifier", verify_instr_2,
                                     key="stage5:verify:refined-candidate")

# Round 2 writes the stored exclusion and the round-1 lead into the prompts
exclusion_fact_id = "fact-38a6be816da6426fbce4f530655a60a1"     # Sue Wootton
res_a, res_b = await ctx.parallel(
    ctx.call("researcher", researcher_a_instruction,
             key="research:A:target-post-mourning-months"),
    ctx.call("researcher", researcher_b_instruction,
             key="research:B:identity-chain-title-provenance"))
critique_feedback = ""
for attempt in range(2):
    candidate = await ctx.call("solver", solver_base + critique_feedback,
                               key="solve:candidate:" + str(attempt))
    verify_instruction = (... + str(candidate) + ...)   # exact current candidate
    verdict = await ctx.call("verifier", verify_instruction,
                             key="verify:candidate:" + str(attempt))
    if verdict.get("accepted") is True:
        break
    critique_feedback = ...   # prior Verifier critique, passed to the next Solver call
\end{lstlisting}
\caption{Case Study 2 on BrowseComp Question~49. The diagram shows the orchestration in each round, and the boxed code gives the core of the two generated scripts with instruction strings omitted. The Round~2 script removes the join Researcher and the Synthesizer, writes the stored exclusion fact and the Round~1 lead into the Researcher instructions, and rebuilds the Verifier instruction from each new candidate before calling the Verifier.}
\label{fig:case2}
\end{figure}

\paragraph{Case Study 3. Verification Redesigned around EvoReflector Feedback.}
Figure~\ref{fig:case3} follows an FSR chemistry question that asks which of four platinum azide complexes gives the sharpest and most clearly defined $^{195}$Pt satellite peaks in the $^{1}$H NMR spectrum, with the required derivations. The Round~1 script runs a Decomposer and two Researchers in parallel, stores their evidence, and relies on a single Verifier that checks every requirement at once. The EvoReflector assessment withholds approval with an internal score of 6.0, because the candidate selects the platinum(IV) complex on the basis of one fact from a disputed pair without weighing the conflicting fact, and because two relaxation thresholds in the derivation disagree with stored facts. The regenerated Round~2 script first reads the status of the disputed facts from \texttt{FactStore} in parallel with targeted research, and its candidate now applies the stored relaxation relations correctly. The EvoReflector assessment again withholds approval with an internal score of 7.0, since the stored facts indicate that the ranking depends on shielding anisotropy and relaxation measurements that are unavailable for all four complexes, whereas the candidate presents its choice as settled.

The Round~3 script reorganizes verification around these two conditions. Two Verifiers run in parallel, one checking relaxation, linewidth, and the strength of the available evidence, and the other checking symmetry, definedness, and completeness. When either Verifier rejects the candidate, a Researcher searches only for the missing measurements, and its findings are consolidated into \texttt{FactStore}. When both Verifiers accept, the script returns one accepting verdict that joins their two critiques. The EvoReflector then approves the round with an internal score of 8.0, and the official rubric score is 7.75 compared with 2.75 for ReAct. Across the three rounds, \texttt{FactStore} grows from 12 to 19 to 24 active facts, so each regenerated script starts from the disputed pair and the documented evidence gap rather than from an empty store.

\begin{figure}[!ht]
\centering
\definecolor{cs0072B2}{HTML}{0072B2}\definecolor{cs009E73}{HTML}{009E73}\definecolor{cs222222}{HTML}{222222}\definecolor{cs666666}{HTML}{666666}\definecolor{csCC79A7}{HTML}{CC79A7}\definecolor{csD55E00}{HTML}{D55E00}\definecolor{csD9D9D9}{HTML}{D9D9D9}\definecolor{csDCEAF6}{HTML}{DCEAF6}\definecolor{csDDF1E8}{HTML}{DDF1E8}\definecolor{csEEEEEE}{HTML}{EEEEEE}\definecolor{csF2F7FB}{HTML}{F2F7FB}\definecolor{csF3E4EE}{HTML}{F3E4EE}\definecolor{csFBE9D9}{HTML}{FBE9D9}
\begin{tikzpicture}[x=1pt,y=0.82pt,line cap=round,line join=round]
\path[use as bounding box] (0,0) rectangle (397,-150.5);
\node[anchor=base,inner sep=0pt,text=cs222222,font=\fontfamily{phv}\fontsize{6.8}{7.8}\selectfont\bfseries] at (58.83,-8) {Round 1};
\filldraw[fill=csF3E4EE,draw=csCC79A7,line width=0.6pt,rounded corners=2pt] (13.2,-15) rectangle (51.88,-28);
\node[anchor=base,inner sep=0pt,text=cs222222,font=\fontfamily{phv}\fontsize{5.6}{6.6}\selectfont] at (32.54,-23.9) {Decomposer};
\filldraw[fill=csDCEAF6,draw=cs0072B2,line width=0.6pt,rounded corners=2pt] (56.88,-15) rectangle (104.47,-28);
\node[anchor=base,inner sep=0pt,text=cs222222,font=\fontfamily{phv}\fontsize{5.6}{6.6}\selectfont] at (80.67,-23.9) {Researcher $\times$2};
\draw[-stealth,draw=cs666666,line width=0.6pt] (58.83,-28.4) -- (58.83,-36.4);
\filldraw[fill=csEEEEEE,draw=cs666666,line width=0.6pt,rounded corners=2pt] (24.65,-37) rectangle (93.01,-50);
\node[anchor=base,inner sep=0pt,text=cs222222,font=\fontfamily{phv}\fontsize{5.6}{6.6}\selectfont] at (58.83,-45.9) {Evidence maintenance};
\draw[-stealth,draw=cs666666,line width=0.6pt] (58.83,-50.4) -- (58.83,-58.4);
\filldraw[fill=csDDF1E8,draw=cs009E73,line width=0.6pt,rounded corners=2pt] (45.43,-59) rectangle (72.24,-72);
\node[anchor=base,inner sep=0pt,text=cs222222,font=\fontfamily{phv}\fontsize{5.6}{6.6}\selectfont] at (58.83,-67.9) {Solver};
\draw[-stealth,draw=cs666666,line width=0.6pt] (58.83,-72.4) -- (58.83,-80.4);
\filldraw[fill=csFBE9D9,draw=csD55E00,line width=0.6pt,rounded corners=2pt] (18.72,-81) rectangle (98.95,-94);
\node[anchor=base,inner sep=0pt,text=cs222222,font=\fontfamily{phv}\fontsize{5.6}{6.6}\selectfont] at (58.83,-89.9) {One Verifier, all checks};
\draw[-stealth,draw=cs666666,line width=0.6pt] (58.83,-94.4) -- (58.83,-102.4);
\filldraw[fill=csFBE9D9,draw=csD55E00,line width=0.8pt,rounded corners=2pt] (4,-103) rectangle (113.67,-116);
\node[anchor=base,inner sep=0pt,text=cs222222,font=\fontfamily{phv}\fontsize{5.8}{6.8}\selectfont\bfseries] at (58.83,-111.9) {EvoReflector $\rightarrow$ another round (6.0)};
\node[anchor=base,inner sep=0pt,text=cs666666,font=\fontfamily{phv}\fontsize{5.4}{6.4}\selectfont] at (58.83,-124.5) {10 jobs, 0.65M tokens, 12 facts};
\node[anchor=base,inner sep=0pt,text=cs222222,font=\fontfamily{phv}\fontsize{6.8}{7.8}\selectfont\bfseries] at (198.5,-8) {Round 2};
\filldraw[fill=csEEEEEE,draw=cs666666,line width=0.6pt,rounded corners=2pt] (143.96,-15) rectangle (209.36,-28);
\node[anchor=base,inner sep=0pt,text=cs222222,font=\fontfamily{phv}\fontsize{5.6}{6.6}\selectfont] at (176.66,-23.9) {Read disputed facts};
\filldraw[fill=csDCEAF6,draw=cs0072B2,line width=0.6pt,rounded corners=2pt] (214.36,-15) rectangle (253.04,-28);
\node[anchor=base,inner sep=0pt,text=cs222222,font=\fontfamily{phv}\fontsize{5.6}{6.6}\selectfont] at (233.7,-23.9) {Researcher};
\draw[-stealth,draw=cs666666,line width=0.6pt] (198.5,-28.4) -- (198.5,-36.4);
\filldraw[fill=csEEEEEE,draw=cs666666,line width=0.6pt,rounded corners=2pt] (164.32,-37) rectangle (232.68,-50);
\node[anchor=base,inner sep=0pt,text=cs222222,font=\fontfamily{phv}\fontsize{5.6}{6.6}\selectfont] at (198.5,-45.9) {Evidence maintenance};
\draw[-stealth,draw=cs666666,line width=0.6pt] (198.5,-50.4) -- (198.5,-58.4);
\filldraw[fill=csDDF1E8,draw=cs009E73,line width=0.6pt,rounded corners=2pt] (185.1,-59) rectangle (211.9,-72);
\node[anchor=base,inner sep=0pt,text=cs222222,font=\fontfamily{phv}\fontsize{5.6}{6.6}\selectfont] at (198.5,-67.9) {Solver};
\draw[-stealth,draw=cs666666,line width=0.6pt] (198.5,-72.4) -- (198.5,-80.4);
\filldraw[fill=csFBE9D9,draw=csD55E00,line width=0.6pt,rounded corners=2pt] (161.77,-81) rectangle (194.52,-94);
\node[anchor=base,inner sep=0pt,text=cs222222,font=\fontfamily{phv}\fontsize{5.6}{6.6}\selectfont] at (178.14,-89.9) {Verifier};
\filldraw[fill=csDCEAF6,draw=cs0072B2,line width=0.6pt,rounded corners=2pt] (199.52,-81) rectangle (235.23,-94);
\node[anchor=base,inner sep=0pt,text=cs222222,font=\fontfamily{phv}\fontsize{5.6}{6.6}\selectfont] at (217.37,-89.9) {Follow-up};
\draw[-stealth,draw=cs666666,line width=0.6pt] (198.5,-94.4) -- (198.5,-102.4);
\filldraw[fill=csFBE9D9,draw=csD55E00,line width=0.8pt,rounded corners=2pt] (143.67,-103) rectangle (253.33,-116);
\node[anchor=base,inner sep=0pt,text=cs222222,font=\fontfamily{phv}\fontsize{5.8}{6.8}\selectfont\bfseries] at (198.5,-111.9) {EvoReflector $\rightarrow$ another round (7.0)};
\node[anchor=base,inner sep=0pt,text=cs666666,font=\fontfamily{phv}\fontsize{5.4}{6.4}\selectfont] at (198.5,-124.5) {14 jobs, 1.05M tokens, 19 facts};
\node[anchor=base,inner sep=0pt,text=cs222222,font=\fontfamily{phv}\fontsize{6.8}{7.8}\selectfont\bfseries] at (338.17,-8) {Round 3};
\filldraw[fill=csDCEAF6,draw=cs0072B2,line width=0.6pt,rounded corners=2pt] (296.57,-15) rectangle (379.77,-28);
\node[anchor=base,inner sep=0pt,text=cs222222,font=\fontfamily{phv}\fontsize{5.6}{6.6}\selectfont] at (338.17,-23.9) {Researcher, evidence tier};
\draw[-stealth,draw=cs666666,line width=0.6pt] (338.17,-28.4) -- (338.17,-36.4);
\filldraw[fill=csEEEEEE,draw=cs666666,line width=0.6pt,rounded corners=2pt] (303.99,-37) rectangle (372.35,-50);
\node[anchor=base,inner sep=0pt,text=cs222222,font=\fontfamily{phv}\fontsize{5.6}{6.6}\selectfont] at (338.17,-45.9) {Evidence maintenance};
\draw[-stealth,draw=cs666666,line width=0.6pt] (338.17,-50.4) -- (338.17,-58.4);
\filldraw[fill=csDDF1E8,draw=cs009E73,line width=0.6pt,rounded corners=2pt] (324.76,-59) rectangle (351.57,-72);
\node[anchor=base,inner sep=0pt,text=cs222222,font=\fontfamily{phv}\fontsize{5.6}{6.6}\selectfont] at (338.17,-67.9) {Solver};
\draw[-stealth,draw=cs666666,line width=0.6pt] (338.17,-72.4) -- (338.17,-80.4);
\filldraw[fill=csFBE9D9,draw=csD55E00,line width=0.6pt,rounded corners=2pt] (295.5,-81) rectangle (334.18,-94);
\node[anchor=base,inner sep=0pt,text=cs222222,font=\fontfamily{phv}\fontsize{5.6}{6.6}\selectfont] at (314.84,-89.9) {Relaxation};
\fill[cs009E73] (332.68,-82.5) circle (3.2pt);
\draw[white,line width=0.8pt] (331.08,-82.5) -- (332.28,-83.8) -- (334.38,-81.2);
\filldraw[fill=csFBE9D9,draw=csD55E00,line width=0.6pt,rounded corners=2pt] (339.18,-81) rectangle (380.83,-94);
\node[anchor=base,inner sep=0pt,text=cs222222,font=\fontfamily{phv}\fontsize{5.6}{6.6}\selectfont] at (360.01,-89.9) {Definedness};
\fill[cs009E73] (379.33,-82.5) circle (3.2pt);
\draw[white,line width=0.8pt] (377.73,-82.5) -- (378.93,-83.8) -- (381.03,-81.2);
\draw[-stealth,draw=cs666666,line width=0.6pt] (338.17,-94.4) -- (338.17,-102.4);
\filldraw[fill=csDDF1E8,draw=cs009E73,line width=0.8pt,rounded corners=2pt] (283.33,-103) rectangle (393,-116);
\node[anchor=base,inner sep=0pt,text=cs222222,font=\fontfamily{phv}\fontsize{5.8}{6.8}\selectfont\bfseries] at (338.17,-111.9) {EvoReflector $\rightarrow$ synthesize (8.0)};
\node[anchor=base,inner sep=0pt,text=cs666666,font=\fontfamily{phv}\fontsize{5.4}{6.4}\selectfont] at (338.17,-124.5) {9 jobs, 1.06M tokens, 24 facts};
\draw[draw=csD9D9D9,line width=0.6pt,dash pattern=on 2pt off 2pt] (128.67,-4) -- (128.67,-125.5);
\draw[draw=csD9D9D9,line width=0.6pt,dash pattern=on 2pt off 2pt] (268.33,-4) -- (268.33,-125.5);
\draw[draw=cs0072B2,line width=0.5pt,dash pattern=on 1.4pt off 1.2pt] (58.83,-126.5) -- (58.83,-132.7);
\draw[draw=cs0072B2,line width=0.5pt,dash pattern=on 1.4pt off 1.2pt] (198.5,-126.5) -- (198.5,-132.7);
\draw[draw=cs0072B2,line width=0.5pt,dash pattern=on 1.4pt off 1.2pt] (338.17,-126.5) -- (338.17,-132.7);
\filldraw[fill=csF2F7FB,draw=cs0072B2,line width=0.6pt,rounded corners=2pt] (0.5,-133.5) rectangle (396.5,-148.5);
\node[anchor=base west,inner sep=0pt,text=cs0072B2,font=\fontfamily{phv}\fontsize{5.8}{6.8}\selectfont\bfseries] at (6,-143.1) {\texttt{FactStore}};
\node[anchor=base,inner sep=0pt,text=cs222222,font=\fontfamily{phv}\fontsize{5.4}{6.4}\selectfont] at (128.67,-143.1) {12 facts carried, incl. a disputed pair};
\node[anchor=base,inner sep=0pt,text=cs222222,font=\fontfamily{phv}\fontsize{5.4}{6.4}\selectfont] at (268.33,-143.1) {19 facts carried, incl. a missing-data gap};
\end{tikzpicture}
\begin{lstlisting}[style=casecode]
# Round 1 relies on a single verifier that checks every requirement at once
for attempt in range(4):
    verifier_instruction = (... + str(candidate) + ...)   # exact current candidate
    verdict = await ctx.call("verifier", verifier_instruction,
                             key="stage4:verify:attempt" + str(attempt))
    if verdict["accepted"]:
        break
    if attempt < 3:
        candidate = await ctx.call("solver", revision_instruction,
                                   key="stage4:revise:attempt" + str(attempt))

# Round 3 splits verification along the conditions the EvoReflector assessment flagged
for attempt in range(3):
    candidate = await ctx.call("solver", solver_instruction,
                               key=f"stage3:solver:attempt{attempt}:candidate")
    verifier_shared = (... + str(candidate) + ...)        # exact current candidate
    relaxation_instruction = verifier_shared + (...)      # relaxation, linewidth, evidence tier
    definedness_instruction = verifier_shared + (...)     # symmetry, definedness, completeness
    verdict_relax, verdict_def = await ctx.parallel(
        ctx.call("verifier", relaxation_instruction,
                 key=f"stage4:verifier:attempt{attempt}:relaxation-linewidth-evidence-tier"),
        ctx.call("verifier", definedness_instruction,
                 key=f"stage4:verifier:attempt{attempt}:symmetry-definedness-completeness"))
    if verdict_relax.get("accepted") and verdict_def.get("accepted"):
        maintenance = await ctx.call("evidence_storesubagent", maintenance_instruction,
            key=f"stage5:evidence-store:attempt{attempt}:maintain-accepted")
        selected_verifier = {"accepted": True, "critique":
            str(verdict_relax.get("critique", "")) + " || "
            + str(verdict_def.get("critique", ""))}
        return {"status": "ready", "selected_candidate": str(candidate),
                "selected_verifier": selected_verifier, ...}
    narrow = await ctx.call("researcher", narrow_instruction,      # missing data only
                            key=f"stage4b:researcher:attempt{attempt}:missing-measured-data")
    await ctx.call("evidence_storesubagent", narrow_consolidation_instruction,
                   key=f"stage4c:evidence-store:attempt{attempt}:consolidate-narrow")
\end{lstlisting}
\caption{Case Study 3 on a FrontierScience-Research chemistry question. The diagram shows the orchestration in each of the three rounds. The boxed code compares the verification stage of the Round~1 and Round~3 scripts with instruction strings omitted. Round~3 replaces the single Verifier with two Verifiers whose scopes follow the conditions flagged during EvoReflector assessment and adds a narrow search for missing measurements. As in Figure~\ref{fig:case1}, the script calls the EvidenceAgent directly through its runtime role \code{evidence\_storesubagent}.}
\label{fig:case3}
\end{figure}

\FloatBarrier

\section{Limitations}
\label{sec:limitations}
COS generates each orchestration program with the base model, so the coordination it produces reflects the planning and coding ability of that model. Self-evolution revises the orchestration program but not the agent roles, tools, or runtime interfaces, so a task that needs a capability outside the existing catalog requires adding the corresponding role or tool. Each additional round adds model calls and execution time, and this cost arises only for tasks whose first round is not approved. Finally, COS does not yet reuse effective orchestration programs across tasks, which is a natural extension of its intra-task self-evolution.

\section{Conclusion}
\label{sec:conclusion}
We presented COS, a code-based multi-agent orchestration framework that generates task-specific scripts using predefined agent roles, tools, and runtime interfaces. 
COS restricts intra-task self-evolution to orchestration code, using execution feedback to adapt coordination strategies while preserving reviewed findings in a shared fact store, without ground-truth answers or model parameter updates. 
Evaluated on four benchmarks for deep research and scientific reasoning, COS achieves the highest accuracy on BrowseComp and the highest success rate on FrontierScience-Research among systems using the same DeepSeek-V4.1-Flash backbone, with its largest gains on open-ended scientific research.
On the BrowseComp ablation set, additional orchestration rounds improve accuracy, while the default evidence-based completion assessment achieves 72\% compared with 74\% for GT-assisted direct stopping. 
These findings show that code-based orchestration enables flexible multi-agent collaboration while maintaining reliable execution control and the continuity of accumulated evidence as coordination evolves.

\bibliographystyle{abbrvnat}
\bibliography{references,appendix}

\clearpage

\appendix
\raggedbottom
\setlength{\emergencystretch}{2em} 
\setlength{\belowcaptionskip}{4pt}   
\renewcommand{\topfraction}{0.9}
\renewcommand{\bottomfraction}{0.8}
\renewcommand{\textfraction}{0.07}
\renewcommand{\floatpagefraction}{0.85}
\setcounter{topnumber}{3}
\setcounter{bottomnumber}{2}
\setcounter{totalnumber}{5}
\setlength{\textfloatsep}{10pt plus 2pt minus 2pt}
\setlength{\floatsep}{8pt plus 2pt minus 2pt}
\setlength{\intextsep}{8pt plus 2pt minus 2pt}

\section*{Technical Appendices and Supplementary Material}
\addcontentsline{toc}{section}{Technical Appendices and Supplementary Material}

This appendix accompanies the main text with the evaluation conventions, execution environment, agent prompt interfaces, extended results, ablation protocols, a worked case study, and the \texttt{FactStore} implementation underlying COS. Appendix~\ref{app:exp} specifies how results are counted and how the runtime, benchmarks, models, and code-generation pipeline are configured; Appendix~\ref{app:prompts} documents the role prompts and their interfaces; Appendix~\ref{app:results} reports the internal evaluation batches together with their resource consumption; Appendix~\ref{app:ablation} describes the ablation protocols; Appendix~\ref{app:case} walks through a single BrowseComp task across two rounds; and Appendix~\ref{app:facts} details \texttt{FactStore} and trace-based diagnosis.

\section{Experimental and Implementation Details}
\label{app:exp}

\subsection{Evaluation Reporting Conventions}
\label{app:conventions}

Because orchestration generation failures, runtime exceptions, timeouts, missing candidate outputs, and judge parse failures can all prevent a task from reaching a final verdict, we adopt the number of actually launched tasks, rather than the nominal dataset size, as the denominator for end-to-end accuracy. Where judge failures occur, we also report a valid-scored accuracy restricted to the subset that received a parseable final judgment. Together with end-to-end accuracy, it separates three situations, in which the system produced no output at all, produced an incorrect answer, or produced an answer that was never effectively scored. 

Concretely, for a run that launches $N_s$ tasks, obtains valid judge verdicts on $N_v$ of them, and receives a correct verdict on $C$, we define
\begin{equation}
  \mathrm{Acc}_{\mathrm{E2E}} = \frac{C}{N_s}, \qquad
  \mathrm{Acc}_{\mathrm{valid}} = \frac{C}{N_v}, \qquad
  \mathrm{Cov}_{\mathrm{judge}} = \frac{N_v}{N_s},
  \label{eq:app-acc}
\end{equation}
where $C$ counts only tasks whose judge explicitly returned a correct verdict. Timeouts, crashes, execution exceptions, missing candidates, and judge parse failures never enter $C$ but always remain in $N_s$. Table~\ref{tab:app-metrics} summarizes how each reported quantity treats failures.

\begin{table}[H]
  \centering
  \caption{Evaluation metrics and their treatment of failures.}
  \label{tab:app-metrics}
  \apptablefont
  \begin{tabularx}{\linewidth}{@{}P{3.0cm}LL@{}}
    \toprule
    Metric & Definition & Failure handling \\
    \midrule
    Launched tasks $N_s$  & Tasks actually started in a run & Included even without a final answer \\
    End-to-end accuracy   & $C/N_s$ & All failures counted as incorrect \\
    Valid-scored accuracy & $C/N_v$ & Diagnostic only; N/A when $N_v=0$ \\
    Judge coverage & $N_v/N_s$ & Reported alongside valid-scored accuracy \\
    Method tokens         & API-returned prompt and completion usage of all COS roles, summed over every attempt, including interrupted ones & Excludes the benchmark judge; calls without returned usage noted separately \\
    Judge tokens & Usage of the benchmark judge & Listed separately; included only in tokens per task \\
    Tokens per task & Method plus judge tokens of the final valid attempt, averaged over questions & Interrupted attempts excluded \\
    Task duration         & Per-task method time; wall time including judging listed separately & Interrupted-then-resumed attempts archived \\
    \bottomrule
  \end{tabularx}
\end{table}

Method token counts span the full pipeline, including multi-turn planning, local repair, evidence maintenance, the EvoReflector assessment and diagnosis calls, and final synthesis, but exclude the benchmark judge. For a round-ablation condition with question set $Q$ ($|Q|=50$), let $\mathcal{A}$ be all launched attempts, including interrupted ones, $a_q^\ast$ the final valid attempt for question $q$, and $M(a)$ and $J(a)$ the method and judge tokens of attempt $a$. Table~\ref{tab:app-resources} reports
\begin{equation}
  T_{\mathrm{method}} = \sum_{a\in\mathcal{A}} M(a), \qquad
  T_{\mathrm{judge}} = \sum_{q\in Q} J(a_q^\ast), \qquad
  \bar{T}_{\mathrm{task}} = \frac{1}{|Q|}\sum_{q\in Q}\bigl(M(a_q^\ast)+J(a_q^\ast)\bigr).
  \label{eq:app-tokens}
\end{equation}
The judge therefore enters only the per-task mean, where it adds less than 1K tokens per task. DeepSeek folds reasoning tokens into completion tokens, so each reasoning token is counted once.

\subsection{Runtime and Execution Overview}
\label{app:runtime}

\begin{figure}[H]
  \centering
  \includegraphics[width=\linewidth]{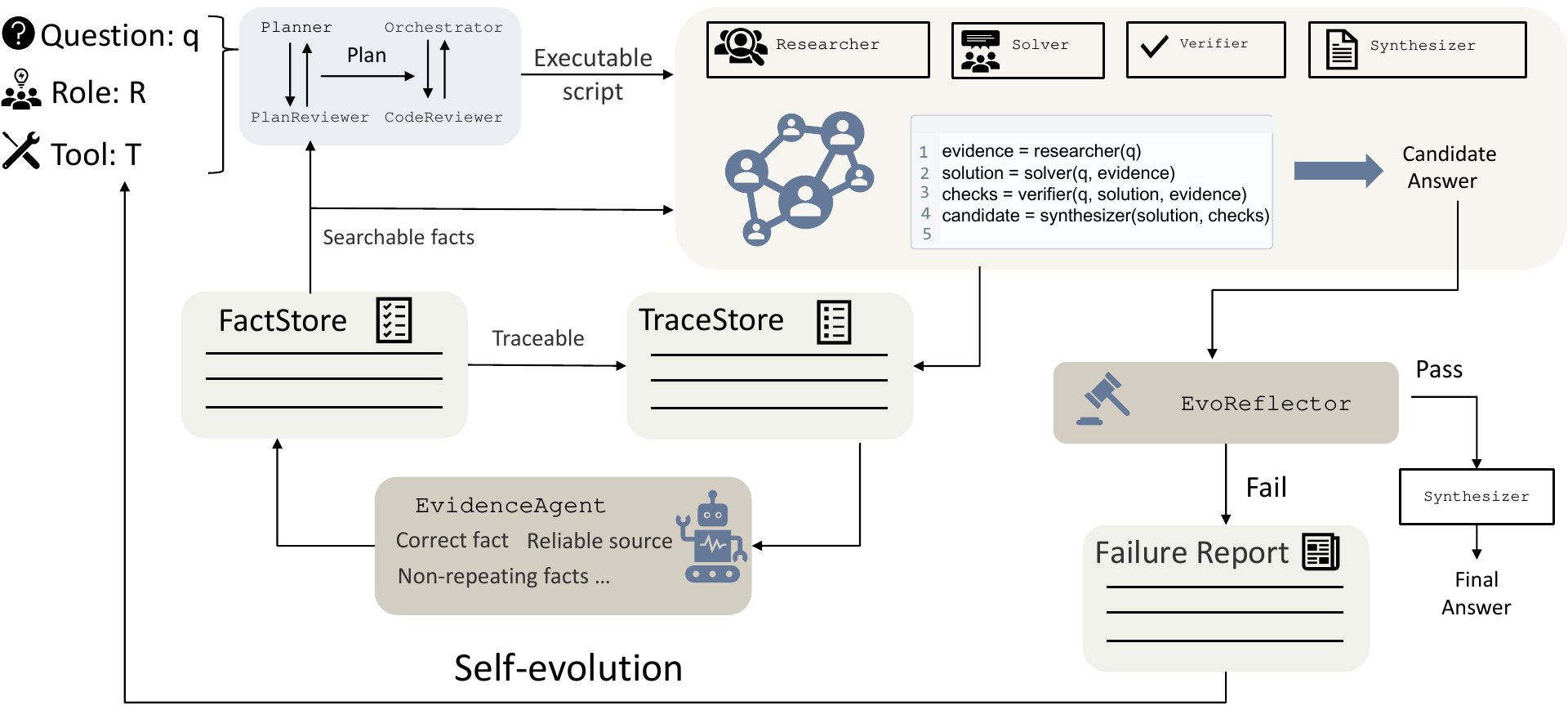}
  \caption{COS runtime execution flow. The left panel covers orchestration generation and validation, including the plan-review and code-repair loops, the center panel covers job execution and fact management, and the right panel covers candidate evaluation, final synthesis, and evolution control. Solid arrows denote data flow within a round, and dashed arrows denote cross-round feedback, through which the Failure Report drives a new plan and script in the next round. \texttt{FactStore}, \texttt{FactFlow}, and \texttt{TraceStore} persist across rounds.}
  \label{fig:app-runtime}
\end{figure}

A single COS task proceeds through three broad stages, illustrated in Figure~\ref{fig:app-runtime}. It begins when the Planner constructs a natural-language plan from the original question, the available role catalog, the budget, and any inherited facts or prior-round diagnostics; the PlanReviewer then audits this plan for task-relationship correctness, role capability alignment, dependency ordering, and parallelism. Only once the plan has been accepted does the Orchestrator translate it into an executable script (\code{async def solve(ctx)}), which in turn passes through AST analysis, restricted compilation, a Fake Context preflight run, and an independent code review before it is cleared for execution. Should the plan fail review, the Planner receives the complete defect list and rewrites it. Should the code fail any validation stage, the Orchestrator revises it from the same approved plan while preserving constraints that already passed, and the revised script re-enters the validation pipeline. This repair loop stays within the current orchestration round.

Once the validated script enters the \texttt{ScriptRuntime}, \code{call}, \code{spawn}, \code{gather}, \code{parallel}, and \code{map} operations are registered as jobs, each identified by a job key that allows identical role invocations to be deduplicated. Data-dependent tasks wait for upstream results before the runtime constructs their downstream instructions, whereas independent calls may proceed concurrently up to a configured limit. COS distinguishes three kinds of retry. Tool-level network retries occur inside a single agent job, code-generation repairs occur within the same round, and a full self-evolution round begins only after a round is not approved. Only the last kind counts as a round in our results; the LLM-call counts in Table~\ref{tab:app-resources} include retried calls, and code repairs stay within their round.

Fact submission follows a controlled path. When a worker explicitly calls \code{facts\_submit}, the host first validates the submission structure and caller identity and then forwards it, together with the associated job, role, round, and trace reference, to the EvidenceAgent for review. Successful submissions atomically update \texttt{FactStore} and append a \texttt{FactFlow} event, after which subsequent agents can query the committed snapshot; ordinary response text never becomes a fact automatically. At the end of each round, the runner asks the EvidenceAgent to review the whole fact table once, and the EvoReflector completion-assessment stage then reviews the candidate against the task constraints using the frozen facts. This assessment determines whether the round is approved for synthesis, while Verifier acceptance is required within the orchestration script. If the round is not approved and another round is available, the EvoReflector performs a separate diagnosis call, retrieving fact, flow, and raw-trace evidence within a bounded scope to compose a Failure Report, which the next-round Planner uses, alongside the permitted inherited facts, to generate a fresh orchestration script. The cycle continues until a round is approved or the round cap triggers best-effort termination, at which point the benchmark scorer independently evaluates the final answer.

Table~\ref{tab:app-runtime-api} lists the runtime interface available to generated scripts. Three persistent stores underlie the runtime. \texttt{FactStore} maintains reviewed, reusable claims together with their sources, versions, and conflict relationships; the \texttt{FactFlow} ledger records observable events such as submissions, reads, explicit-ID transfers, and status updates; and \texttt{TraceStore} preserves raw agent, tool, and orchestration call fragments indexed by stable Trace IDs. Appendix~\ref{app:facts} gives their complete field definitions and retrieval constraints.

\begin{table}[H]
  \centering
  \caption{Runtime API exposed to generated orchestration scripts.}
  \label{tab:app-runtime-api}
  \appwidetablefont
  \begin{tabularx}{\linewidth}{@{}P{1.6cm}P{5.6cm}L@{}}
    \toprule
    API & Call form & Return and dependency semantics \\
    \midrule
    Single job & \code{await ctx.call(role, instr, key, max\_turns, timeout)} & Blocks until the role result is available; structured roles return typed values \\
    Spawn job  & \code{ctx.spawn(role, instr, key, ...)} & Returns a JobHandle immediately, not the agent result \\
    Gather     & \code{await ctx.gather(*handles, failure\_policy, cancel\_remaining)} & Collects spawned handles; \code{collect} returns a JobOutcome with succeeded/result/failure \\
    Parallel   & \code{await ctx.parallel(*branches)} & Results in argument order; fail-fast \\
    Map        & \code{await ctx.map(async\_fn, items)} & Results in input order; items must be independent \\
    Cancel     & \code{await ctx.cancel(handle, reason)} & Stops a previously spawned, still-running job \\
    Fact index & \code{await ctx.facts\_index(keyword, statuses, rounds)} & Revision plus a fact\_id/summary/status directory \\
    Fact query & \code{await ctx.facts\_query(keyword, fact\_ids, statuses, rounds)} & Full fact objects with source, status, round, and conflicts \\
    Budget     & \code{ctx.remaining\_budget()} & Synchronous, read-only usage snapshot \\
    \bottomrule
  \end{tabularx}
\end{table}

\subsection{Benchmarks and Judge Configuration}
\label{app:benchmarks}

We evaluate on BrowseComp~\citep{wei2025browsecompsimplechallengingbenchmark}, the Olympiad (FSO) and Research (FSR) splits of FrontierScience~\citep{wang2026frontierscienceevaluatingaisability}, and xbench-DeepSearch-2510~\citep{xbench2025deepsearch,xbench2025deepsearch2510}. Web search is disabled for FrontierScience, as described in Section~\ref{sec:setup}, and web search for the other benchmarks applies a blocklist of answer-hosting domains.

Table~\ref{tab:app-protocol} lists how our evaluation settings differ from the original benchmark protocols.

\begin{table}[H]
  \centering
  \caption{Protocol differences between the original benchmarks and the COS internal settings.}
  \label{tab:app-protocol}
  \appwidetablefont
  \begin{tabularx}{\linewidth}{@{}P{2.2cm}P{3.4cm}L@{}}
    \toprule
    Dimension & Original / public & COS internal \\
    \midrule
    BrowseComp scale & Full 1,266 questions & Main results use all 1,266 questions, the round ablation uses a fixed random subset of 50, and other batches use different question sets \\
    BrowseComp judge & Varies by system & BrowseComp-Plus template, fixed \code{gpt-4.1} \\
    xbench-2510 input & Human-entered via product UI & Automated solving through API and search tools \\
    xbench-2510 judge & Unified LLM judge per evaluation card & Custom Chinese judge with exact-marker priority \\
    Answer-domain blocking & System-specific & Blocklist applied \\
    \bottomrule
  \end{tabularx}
\end{table}

\paragraph{Judge Prompt Templates.}
The BrowseComp batches are scored with the semantic-equivalence template of BrowseComp-Plus~\citep{chen2025browsecompplus}. The templates below are reproduced from the COS source code, with curly-brace fields serving as format-time placeholders and ``\texttt{...}'' marking elided passages.

\begin{promptbox}{BrowseComp-Plus semantic grading template (benchmarks/judges/browsecomp\_plus.py)}
Judge whether the following [response] to [question] is correct or not based on the
precise and unambiguous [correct_answer] below.

[question]: {question}
[response]: {response}
[correct_answer]: {correct_answer}

Your judgement must be in the format and criteria specified below,
extracted_final_answer, The final exact answer extracted from the [response].
[correct_answer]: Repeat the [correct_answer] given above.
reasoning, Explain why the extracted_final_answer is correct or incorrect ...
correct, Answer 'yes' if extracted_final_answer matches the [correct_answer] ...
confidence, The extracted confidence score between 0% and 100% from [response].
\end{promptbox}

\begin{promptbox}{FSO reference-answer template (benchmarks/judges/frontier\_science.py)}
You are grading an attempted answer to a science olympiad problem. ...
Mark the attempted answer as correct if it fully matches the reference answer or is
otherwise equivalent. ... Write "VERDICT: CORRECT" or "VERDICT: INCORRECT".

The problem, {problem}
The reference answer, {reference_answer}
The attempted answer, {answer}
\end{promptbox}

\begin{promptbox}{FSR rubric template (benchmarks/judges/frontier\_science.py)}
You are grading a science exam. ... Evaluate the attempted answer against the provided
rubric. ... Return the absolute total number of points earned. ... Write VERDICT:
{total_points} in the last line of your response.

Problem, {question}
Rubric, {rubric}
Attempted Answer, {answer}
\end{promptbox}

\ifdefined\cosehascjk
\begin{plainbox}{xbench-DeepSearch-2510 judge template (benchmarks/judges/xbench.py; used only when the exact-marker match fails)}
\begin{CJK}{UTF8}{gbsn}
你是一个通用人工智能助手。根据下面给出的[正确答案]，判断以下对[原问题]的[回答]是否正确。\\
{[}原问题{]}: \{question\} \quad {[}正确答案{]}: \{correct\_answer\}\\
{[}参考解题步骤{]}: \{reference\_steps\} \quad {[}回答{]}: \{response\}\\
最终答案, \texttt{...} \quad 解释, \texttt{...} \quad 结论, 正确/错误
\end{CJK}

\smallskip
\textit{English gloss.} You are a general-purpose AI assistant. Based on the [correct answer] below, judge whether the following [response] to the [original question] is correct. Output the final answer, an explanation, and a verdict (correct/incorrect).
\end{plainbox}
\else
\begin{plainbox}{xbench-DeepSearch-2510 judge template, English gloss of the Chinese original (benchmarks/judges/xbench.py)}
You are a general-purpose AI assistant. Based on the [correct answer] given below, judge whether the following [response] to the [original question] is correct.\\
{[}original question{]}: \{question\} \quad {[}correct answer{]}: \{correct\_answer\}\\
{[}reference solution steps{]}: \{reference\_steps\} \quad {[}response{]}: \{response\}\\
Final answer, \texttt{...} \quad Explanation, \texttt{...} \quad Verdict, correct / incorrect
\end{plainbox}
\fi

\subsection{Model and Resource Budgets}
\label{app:budgets}

The responsibilities, tool permissions, turn limits, and generation budgets of each role are determined jointly by source-code defaults and per-run configuration overrides. Tables~\ref{tab:app-models} and~\ref{tab:app-budgets} describe the round ablation. Both the round ablation and the headline results in Table~\ref{tab:results} use DeepSeek-V4.1-Flash for all method roles, and in the headline runs, each working agent uses \code{max\_turns=25} and keeps its 16 most recent messages when its context is compacted. The \code{max\_tokens} field caps the output of a single API call, and no per-task total token budget was configured for these runs.

\begin{table}[H]
  \centering
  \caption{Agent model and sampling configuration in the round ablation. All method roles use DeepSeek-V4.1-Flash.}
  \label{tab:app-models}
  \appwidetablefont
  \begin{tabularx}{\linewidth}{@{}LP{2.6cm}P{3.0cm}r@{}}
    \toprule
    Role / stage & Temperature & Max turns & Output cap \\
    \midrule
    Planner & 0.1 (thinking, effort low) & 1 completion per plan attempt & 8,192 \\
    PlanReviewer & 0.0 & 1 completion per candidate & 2,048 \\
    Orchestrator / code repair & 0.1 & 1 completion per attempt & 16,384 \\
    CodeReviewer & 0.0 & 1 completion per candidate & 2,048 \\
    Workers (Researcher, Solver, Verifier, Synthesizer, Decomposer) & Profile default & 25 & 32,768 \\
    EvidenceAgent & Profile default & 25 & 8,192 \\
    EvoReflector (Assessment) & Profile default & 25 & 8,192 \\
    EvoReflector (Diagnosis) & Profile default & 25 & 8,192 \\
    \midrule
    BrowseComp judge (\code{gpt-4.1}) & Provider default & Up to 10 parse attempts & 4,096 \\
    \bottomrule
  \end{tabularx}
\end{table}

\begin{table}[H]
  \centering
  \caption{Execution budgets and stopping conditions in the round ablation.}
  \label{tab:app-budgets}
  \apptablefont
  \begin{tabularx}{\linewidth}{@{}P{3.6cm}P{3.4cm}L@{}}
    \toprule
    Setting & Value & Notes \\
    \midrule
    Max orchestration rounds & 1, 3, or 5 per condition & Early stop when a round is approved \\
    Code repairs per round & Up to 3 after initial generation & Same approved plan throughout \\
    Max jobs per round & 128 & Runner reserves terminal and evidence slots \\
    Agent concurrency & 4 parallel jobs & Within each task \\
    Max total tokens & Not configured & Per-model and service limits apply \\
    Per-task wall-clock limit & Not configured & Duration reported from measurements \\
    \bottomrule
  \end{tabularx}
\end{table}

\subsection{Plan-to-Code Generation and Validation}
\label{app:plan2code}

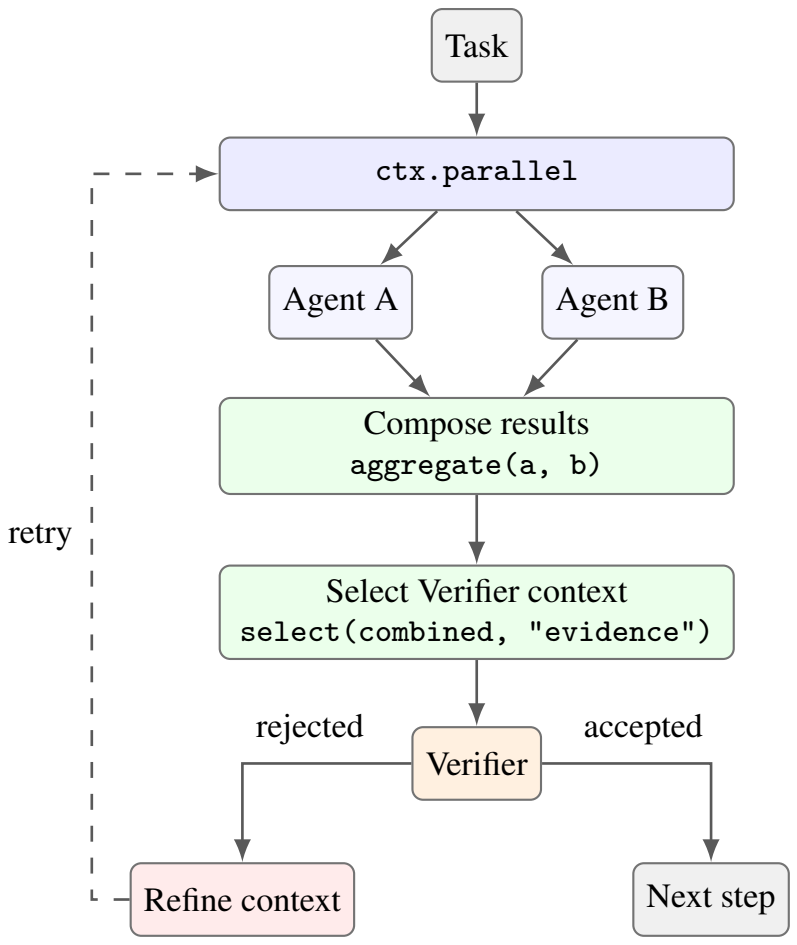
\begin{figure}[H]
  \centering
  \begin{minipage}[c]{0.53\linewidth}
\begin{lstlisting}[style=casecode,numbers=left,numberstyle={\fontsize{5.2}{6}\selectfont\color[HTML]{6A737D}},numbersep=5pt,xleftmargin=14pt]
context = task
for attempt in range(MAX_TRIES):
    a, b = await ctx.parallel(
        ctx.call("agent_a", context, key=...),
        ctx.call("agent_b", context, key=...))
    combined = aggregate(a, b)
    verifier_input = select(combined, "evidence")
    verdict = await ctx.call(
        "verifier", verifier_input, key=...)
    if verdict.get("accepted") is True:
        next_step(combined)
        break
    context = refine(task, verdict.get("critique"))
\end{lstlisting}
  \end{minipage}\hfill
  \begin{minipage}[c]{0.44\linewidth}
  \centering
  \begin{tikzpicture}[x=1cm,y=1cm,>=latex,font=\fontsize{6.4}{7.4}\selectfont,
    box/.style={draw=black!55,rounded corners=2pt,inner sep=2.5pt,align=center,minimum height=0.48cm},
    arr/.style={->,draw=black!65,line width=0.5pt}]
    \node[box,fill=black!6] (task) at (0,0) {Task};
    \node[box,fill=blue!8,minimum width=3.4cm] (par) at (0,-0.85) {\texttt{ctx.parallel}};
    \node[box,fill=blue!4] (a) at (-0.9,-1.7) {Agent A};
    \node[box,fill=blue!4] (b) at (0.9,-1.7) {Agent B};
    \node[box,fill=green!8,minimum width=3.4cm] (agg) at (0,-2.65) {Compose results\\\texttt{aggregate(a, b)}};
    \node[box,fill=green!8,minimum width=3.4cm] (sel) at (0,-3.75) {Select Verifier context\\\texttt{select(combined, "evidence")}};
    \node[box,fill=orange!12] (ver) at (0,-4.75) {Verifier};
    \node[box,fill=black!6] (next) at (1.55,-5.65) {Next step};
    \node[box,fill=red!8] (ref) at (-1.55,-5.65) {Refine context};
    \draw[arr] (task) -- (par);
    \draw[arr] (par) -- (a);
    \draw[arr] (par) -- (b);
    \draw[arr] (a) -- (agg);
    \draw[arr] (b) -- (agg);
    \draw[arr] (agg) -- (sel);
    \draw[arr] (sel) -- (ver);
    \draw[arr] (ver.east) -| node[pos=0.3,above] {accepted} (next.north);
    \draw[arr] (ver.west) -| node[pos=0.3,above] {rejected} (ref.north);
    \draw[arr,dashed] (ref.west) -- ++(-0.25,0) |- node[pos=0.25,left] {retry} (par.west);
  \end{tikzpicture}
  \end{minipage}
  \caption{Executable code unifies control flow and data flow. The illustrative script issues parallel calls (lines 3--5), composes their results (line 6), constructs the Verifier input selectively (line 7), branches on the verdict (lines 10--12), and retries with a refined context inside a bounded loop (lines 2 and 13).}
  \label{fig:app-code-orchestration}
\end{figure}

The central design constraint of the Plan-to-Code pipeline is the strict separation of task strategy from script implementation. At the strategy level, the Planner writes only role-call sequences, responsibilities, dependencies, parallelism, and the necessary verification and synthesis steps, and never candidate answers or executable code. The PlanReviewer then audits entity relationships, role permissions, execution order, parallel independence, result passing, and output-format requirements, and only after the plan passes this review does the Orchestrator translate it into a Python script rooted at \code{async def solve(ctx)}. Figure~\ref{fig:app-code-orchestration} illustrates how executable code unifies control flow and data flow, and Algorithm~\ref{alg:app-plan2code} gives the full procedure.

\begin{algorithm}[H]
  \caption{Plan-to-Code Generation, Review, and Repair}
  \label{alg:app-plan2code}
  \begin{algorithmic}[1]
    \Require task $q$, configuration $\mathcal{C}=(\mathcal{R},\mathcal{T},\mathcal{I})$, round $k$, budget $\beta$, inherited facts $\mathcal{F}^{k-1}$, Failure Report $d^{k-1}$, repair limit $K=3$
    \Ensure $(P^k, f^k)$, a validated script and no failure reason, or $P^k=\varnothing$ and a failure reason $f^k$
    \State $\pi^k \gets \varnothing$;\; $\pi^\star \gets \varnothing$;\; $c \gets d^{k-1}$
    \For{$i = 1$ \textbf{to} $1 + K$}
      \State $\pi^k \gets \operatorname{Planner}(q, \mathcal{C}, \mathcal{F}^{k-1}, d^{k-1}, \pi^k, c)$ \Comment{Eq.~\eqref{eq:planner}}
      \State $r \gets \operatorname{PlanReviewer}(q, \mathcal{R}, \mathcal{F}^{k-1}, d^{k-1}, \pi^k)$
      \If{$r.\mathit{accepted}$}
        \State $\pi^\star \gets \pi^k$;\; \textbf{break}
      \EndIf
      \State $c \gets$ all material issues in $r$ with their suggested fixes
    \EndFor
    \If{$\pi^\star = \varnothing$} \State \Return $(\varnothing, c)$ \Comment{plan-review attempts exhausted} \EndIf
    \State $h \gets \varnothing$ \Comment{repair history}
    \For{$j = 1$ \textbf{to} $1 + K$}
      \State $P^k \gets \operatorname{Orchestrator}(q, \pi^k, \mathcal{C}, \mathcal{F}^{k-1}, d^{k-1}, h)$ \Comment{Eq.~\eqref{eq:codegen}}
      \State $\delta \gets \textsc{AstPolicy}(P^k)$
      \If{$\delta = \varnothing$} \State $\delta \gets \textsc{Compile}(P^k)$ \EndIf
      \If{$\delta = \varnothing$} \State $\delta \gets \textsc{Preflight}(P^k, \textsc{FakeContext})$ \EndIf
      \If{$\delta \neq \varnothing$}
        \State $h \gets h \cup \{(P^k, \delta)\}$;\; \textbf{continue}
      \EndIf
      \State $r \gets \operatorname{CodeReviewer}(q, \pi^\star, \text{role schemas}, P^k, \mathcal{F}^{k-1}, d^{k-1}, h)$
      \If{$r.\mathit{accepted}$} \State \Return $(P^k, \varnothing)$ \Comment{ready for execution} \EndIf
      \State $h \gets h \cup \{(P^k, r.\mathit{issues})\}$ \Comment{preserve satisfied constraints}
    \EndFor
    \State \Return $(\varnothing, h)$ \Comment{script-repair attempts exhausted}
  \end{algorithmic}
\end{algorithm}

Here $P^k=\varnothing$ denotes \code{generated=None}, and $f^k$ records the \code{fallback\_reason}. The configuration $\mathcal{C}$ supplies the role catalog and runtime interfaces, and $\pi^\star$ denotes the accepted version of $\pi^k$ used in Eq.~\eqref{eq:codegen}. Equations~\eqref{eq:planner} and~\eqref{eq:codegen} summarize generation; the calls additionally use budget $\beta$ and within-round retry context, the previous plan and review feedback $c$ for the Planner, and repair history $h$ for the Orchestrator. Plan-review rejection triggers a new Planner attempt; script-validation rejection triggers repair by the Orchestrator under the same accepted plan. If either attempt budget is exhausted, Algorithm~\ref{alg:cos} hands control to the configured fallback and returns its result. No generated script is executed, and this generation failure is not passed directly to the EvoReflector.

Within the generation procedure, each candidate script passes through the cascade of validation layers summarized in Table~\ref{tab:app-validation}. Each layer has a narrowly defined scope. This separation keeps validation tractable while still catching interface mismatches and departures from the approved plan.

\begin{table}[H]
  \centering
  \caption{Validation layers in the Plan-to-Code pipeline.}
  \label{tab:app-validation}
  \appwidetablefont
  \begin{tabularx}{\linewidth}{@{}P{2.3cm}LL@{}}
    \toprule
    Layer & Checks & Blocking condition \\
    \midrule
    Plan review & Role existence, capability match, dependency order, parallel independence, task coverage & Undeclared fields, unregistered roles, code mixed into the plan \\
    AST analysis & Single entry \code{async def solve(ctx)}, restricted syntax, declared API and role usage, proposal contract, and loop-key stability & Imports, global and nonlocal statements, classes, lambdas, \code{while} and \code{async for} loops, \code{with} statements, \code{del}, \code{yield}, comprehensions, and unstable loop keys \\
    Restricted compilation & Compiles in a sandbox without arbitrary module loading & Syntax errors or restricted names \\
    Preflight & Runs the normal path with schema-shaped dummy results & Structured-interface or proposal-contract failure on the simulated path \\
    Code review & Normal-path runnability and fidelity to the approved plan & Interface incompatibility or material deviation from the approved strategy \\
    Local repair & Fixes current defects while preserving correct elements & Generation stops after 3 failed repair attempts \\
    \bottomrule
  \end{tabularx}
\end{table}

After a validated script is executed, it returns a Proposal with exactly six fields, namely \code{status}, \code{selected\_candidate}, \code{selected\_verifier}, \code{facts}, \code{issues}, and \code{synthesis\_context}. The \code{selected\_verifier} field must carry the unmodified Verifier result for the current exact candidate, since any change to the candidate invalidates that verdict and requires re-verification, whereas the \code{facts} field is purely diagnostic and never writes to the shared \texttt{FactStore}. After execution, the host takes the latest Verifier job whose instruction contains the selected candidate, matched as whole words after whitespace normalization, and accepts \code{selected\_verifier} only if that job succeeded, returned exactly the fields \code{accepted} and \code{critique} with \code{accepted} true, and equals \code{selected\_verifier}. A later failed or rejecting verification of the same candidate therefore invalidates an earlier acceptance. Otherwise the host marks the proposal incomplete. When a script runs several Verifiers, \code{selected\_verifier} must still equal the result of that single job, so a verdict assembled from several Verifier results does not pass this check. Because the match is textual, the check binds the verdict to a Verifier instruction that contains the candidate text, not to a stable candidate identifier. In the FSR experiments, the EvoReflector assigns an internal score out of 10, without access to reference answers or the official grading rubric, and approves a round only when this score exceeds 7, so the combined verdict in Figure~\ref{fig:case3} was followed by synthesis.

\subsection{Execution Environment and Reproducibility}
\label{app:env}

The COS implementation is released at \url{https://github.com/yiranz624/COS} under the Apache-2.0 license. It is built on Python~3.12 (slim Bookworm) with uv~0.8.22, and all dependencies are locked in \code{uv.lock}. At runtime, search and model requests are routed through configured Serper/Jina, DeepSeek, and OpenRouter endpoints. The generated scripts and traces make each run inspectable, and the saved responses allow it to be replayed. Online reruns call live services, whose model revisions, index refreshes, and rate limits change over time. Table~\ref{tab:app-env} lists the environment, and the command below reproduces the case study of Appendix~\ref{app:case}. The reproduction guide \code{docs/REPRODUCIBILITY.md} in the repository describes data preparation and local setup.

\begin{table}[H]
  \centering
  \caption{Execution environment.}
  \label{tab:app-env}
  \apptablefont
  \begin{tabularx}{\linewidth}{@{}P{2.6cm}L@{}}
    \toprule
    Item & Value or path \\
    \midrule
    Source code & \url{https://github.com/yiranz624/COS} (Apache-2.0) \\
    Data & Round ablation, \code{data/browsecomp-ablation-50-current-20261009/}; SHA-256 in \code{experiment.json} \\
    Models & Planner and workers, DeepSeek-V4.1-Flash (orchestration profile \code{deepseek\_v4\_flash}); BrowseComp judge, \code{gpt-4.1} via OpenRouter \\
    Container & \code{python:3.12-slim-bookworm}, uv 0.8.22; image digest in \code{experiment.json} \\
    Search and fetch & Serper Google endpoint; Jina reader with HTTP fallback \\
    Code execution & E2B code interpreter \\
    \bottomrule
  \end{tabularx}
\end{table}

\begin{promptbox}{Reproduction command (BrowseComp Question 49)}
ROLECHANGE_V6_MODE=slice .venv/bin/python -m benchmarks.runner.run_subprocess \
  --benchmark browsecomp --strategy rolechange_self_evolving_v6 \
  --question-ids 49 --no-shuffle --concurrency 1 \
  --orchestration-profile deepseek_v4_flash --out results/repro-q49
\end{promptbox}

Per-task artifacts are organized hierarchically by benchmark, question number, round condition, attempt, and round subdirectory, as shown below for the 3-round condition of Question~49.

\begin{promptbox}{Per-task artifact layout}
results/v6-round-ablation-50-20261009-210633/rounds_3/trials/49/
|-- config.json                       # task execution parameters
|-- result.json                       # question, answer, score, usage, trace index
|-- evolution.json                    # task-level evolution summary
|-- trace.jsonl                       # framework top-level event sequence
|-- agent/final_answer.txt            # final output text
|-- agent_traces/evolution_round_XX/  # per-agent raw call and tool traces
`-- generated/
    |-- evidence_store.json           # revisioned facts with submissions and history
    |-- evolution_manifest.json       # round count, completion-assessment status, evolution record
    |-- fact_flow/events.jsonl        # attempt-level \texttt{FactFlow} append log
    |-- trace_store/raw_trace.jsonl   # searchable raw records keyed by trace_id
    `-- evolution_round_XX/
        |-- manifest.json             # round generation and execution state
        |-- plan/plan.md              # Planner output
        |-- plan/planner_prompt.md    # instantiated Planner input
        |-- solve.py                  # generated orchestration script
        |-- orchestration_live.jsonl  # runtime and Job live events
        |-- fact_flow/snapshot.json   # flow events frozen at this round
        |-- evidence_maintenance/     # submissions, reviews, revision snapshots
        `-- terminal_review/          # assessment, Failure Report, slice, budget
\end{promptbox}

\FloatBarrier
\section{Agent Prompts and Interfaces}
\label{app:prompts}

This section presents the system prompts as defined in the COS source code and explains how the runner assembles role inputs, tool definitions, JSON schemas, and task-level context into the prompts that are actually sent to the model. Curly-brace fields mark placeholders filled at call time. The excerpts below are stable templates, and the instantiated prompts for each trial are stored in its artifact directory. Table~\ref{tab:app-roles} summarizes each role's inputs, tools, and output contract.

\begin{table}[H]
  \centering
  \caption{Agent roles, tool access, and output contracts.}
  \label{tab:app-roles}
  \appwidetablefont
  \setlength{\tabcolsep}{4pt}
  \begin{tabularx}{\linewidth}{@{}P{2.05cm}LP{3.1cm}P{3.2cm}@{}}
    \toprule
    Role & Invocation context & Tool access & Output contract \\
    \midrule
    Planner & Task, role catalog, budget, round, active/disputed facts, prior Failure Report & None; facts are read by the host & Natural-language plan (no answers, no code) \\
    PlanReviewer & Task, role catalog, candidate plan, inherited facts, prior Failure Report & None & JSON, \code{accepted}, \code{critique}, \code{issues}, \code{suggested\_changes} \\
    Orchestrator & Task, approved plan, ctx API, role schemas, budget, inherited facts, prior Failure Report; repair history if any & Declared ctx API only & Python source, \code{async def solve(ctx)} \\
    CodeReviewer & Task, approved plan, role schemas, source, inherited facts, prior Failure Report, repair history & None & Same JSON schema as PlanReviewer \\
    \midrule
    Researcher & Instruction built by the orchestration script & \code{web\_search}, \code{web\_fetch}, \code{run\_python\_code}, fact tools & Text with findings and source URLs \\
    Solver & Instruction built by the orchestration script & \code{run\_python\_code} (no web by default) & Candidate text with supporting evidence \\
    Verifier & Exact candidate text and original task & \code{web\_search}, \code{web\_fetch}, \code{run\_python\_code}, fact tools & JSON, \code{accepted}, \code{critique} \\
    Synthesizer & Intermediate results and the task's format requirements & No research tools & Self-contained answer text \\
    \midrule
    EvidenceAgent & Submission packet, fact index, related details, trace refs & \code{facts\_index}, \code{facts\_query} & JSON, \code{summary}, \code{fact\_refs}, \code{changes}, \code{submitted\_fact\_ref} \\
    EvoReflector (Assessment) & Task, candidate, frozen facts & \code{facts\_index}, \code{facts\_query} (frozen snapshot) & Per-constraint status and an approval decision, \code{approve\_synthesis} or \code{evolve} \\
    EvoReflector (Diagnosis) & Task, candidate, assessment, diagnostic bundle & \code{facts\_index/query}, \code{trace\_index/query} & Failure Report, root causes, evolution mode, Planner instructions \\
    \bottomrule
  \end{tabularx}
  \apptablenote{The EvidenceAgent runs under the runtime role \code{evidence\_storesubagent}. The EvoReflector decides whether to approve synthesis during completion assessment, while Verifier acceptance is required within the orchestration script.}
\end{table}

\subsection{Planner}
\label{app:prompt-planner}

The Planner is invoked once at the start of each round with the original task, the inherited facts, the prior round's feedback, and the current round number. Prior-round plans, prior Python source, and raw traces are deliberately excluded from its context, so that each round's strategy is derived afresh from the task and the accumulated evidence instead of being patched onto old code.

\begin{promptbox}{Planner system prompt (excerpt)}
You are the high-level coordinator for a team of agents. Produce a concise,
task-specific plan in natural language. ... Select agents only from the supplied
catalog and only when their stated responsibilities match the task; no agent is
mandatory. Keep a big-picture view and do not solve the task. Do not include
implementation mechanics such as programming languages, pseudocode, APIs, ...
\end{promptbox}

\begin{promptbox}{Planner user message template (excerpt)}
# High-level agent orchestration planning request
## Task
{task}
## Available agents
{role_catalog}
## Required plan
For each stage, state only,
1. When the stage begins or what prior result triggers it.
2. Which agent is called and what high-level task it performs.
3. Which calls are independent and may run in parallel.
4. Which agent, if any, receives the result next.
{optional_review_feedback_and_previous_plan}
\end{promptbox}

\subsection{PlanReviewer}
\label{app:prompt-planreviewer}

The PlanReviewer acts as an independent check on the Planner's output, rejecting any plan that invents agents absent from the catalog, assigns work outside a role's declared responsibilities, or drifts into implementation details such as code snippets or API names.

\begin{promptbox}{PlanReviewer system prompt (excerpt)}
You are the independent reviewer of a high-level multi-agent orchestration plan.
... Before deciding, complete a full pass over every acceptance criterion and collect
all material defects; do not stop reviewing after the first defect. ...
Return only JSON with exactly four fields, accepted, critique, issues, suggested_changes.
\end{promptbox}

\subsection{Orchestrator}
\label{app:prompt-orchestrator}

Once the plan passes review, the Orchestrator translates it into an executable script. Its inputs comprise the task description, the approved plan, the ctx API documentation, all role result contracts, the budget, the generation constraints, and, from the second round on, the inherited facts and the previous Failure Report; during a repair cycle, the accumulated repair history is appended as well.

\begin{promptbox}{Orchestrator system prompt (excerpt)}
You are the Orchestrator and orchestration-script author for an agent runtime.
Your sole job is to translate the current task into a safe, task-specific Python
control-flow script; you must not research or answer the task yourself. ...
Return only executable source code beginning with async def solve(ctx).
\end{promptbox}

\begin{table}[H]
  \centering
  \caption{Worker system prompts (excerpts).}
  \label{tab:app-workers}
  \apptablefont
  \begin{tabularx}{\linewidth}{@{}P{1.95cm}L@{}}
    \toprule
    Role & System prompt \\
    \midrule
    Researcher & \textit{Investigate the requested question using reliable evidence. Use tools when needed, prefer primary sources, reconcile conflicting evidence, and return a concise research result with source URLs.} \\
    Solver & \textit{Construct the strongest possible solution to the user's problem. Follow all constraints and return a self-contained candidate solution.} \\
    Verifier & \textit{Independently verify the candidate solution against the stated problem. Accept only if the solution is correct, complete, and follows every requirement.} \\
    Synthesizer & \textit{Combine the supplied intermediate results into one coherent final answer. Resolve inconsistencies, preserve important qualifications, and follow the original task's requested format.} \\
    Decomposer & \textit{Break the user's task into a concise list of independent, actionable subproblems.} \\
    \bottomrule
  \end{tabularx}
\end{table}

\subsection{CodeReviewer}
\label{app:prompt-codereviewer}

The CodeReviewer examines a script only after static analysis, restricted compilation, and the preflight run have all passed. It applies a deliberately narrow acceptance standard, confirming that the script can run with the declared API and result contracts while faithfully implementing the approved plan, and it explicitly disregards robustness, fault tolerance, and edge-case handling, which are addressed elsewhere in the pipeline.

\subsection{Worker Roles}
\label{app:prompt-workers}

Each worker operates under a short system prompt that fixes its core responsibility (Table~\ref{tab:app-workers}); beyond these prompts, the orchestration script supplies task-specific instructions and evidence context at call time. These instructions are regenerated with the script in every round, so self-evolution changes them while the system prompts stay fixed. The Synthesizer serves two purposes. A script can call it to condense intermediate results, as in Round~1 of Appendix~\ref{app:case}, and after an approved round the host calls it once more, outside the script, to write the final answer from the approved candidate and its supporting facts.

\subsection{EvidenceAgent}
\label{app:prompt-evidence}

The EvidenceAgent maintains the attempt-local \texttt{FactStore}, relying exclusively on the supplied compact fact packet and the \code{facts\_index}/\code{facts\_query} tools. Its judgments about duplication, conflict, and retention use the submitted evidence and stored facts.

\begin{promptbox}{EvidenceAgent system prompt (excerpt)}
Maintain the attempt-local evidence fact table. ... For queries and summaries return
fact_refs, summary, and changes=[]. For maintenance propose add/update/delete changes,
each with a concrete reason. ... Evaluate every new_facts entry using evidence_excerpt
and related_existing_facts. ... Store only active or disputed. ... Return JSON only.
\end{promptbox}

\subsection{EvoReflector Completion Assessment and Failure Diagnosis}
\label{app:prompt-evoreflector}

The EvoReflector operates in two stages. Completion assessment uses only the task, candidate, and frozen facts to judge whether the evidence supports the candidate answer. If the round is not approved and another round is available, a separate failure-diagnosis call uses the assessment and relevant execution evidence to produce a Failure Report. The original runs implemented these stages through distinct role interfaces; this paper groups them under one logical module without changing the prompt bodies, tool permissions, call sequence, or recorded resource counts. Completion assessment determines whether the round is approved for synthesis, while Verifier acceptance is required within the orchestration script. The GT-assisted ablation in Appendix~\ref{app:ablation} replaces this default approval rule with direct correctness-based routing.

\begin{promptbox}{EvoReflector completion-assessment prompt (excerpt)}
Audit the current candidate as the final evidence review before synthesis. Read only
task, candidate_answer and the frozen facts table. Enumerate task constraints; for each
give satisfied, unsatisfied or unknown, supporting fact_ids, and a concrete explanation.
Recommend approve_synthesis only for a nonempty candidate adequately supported by facts.
\end{promptbox}

\begin{promptbox}{EvoReflector failure-diagnosis prompt (excerpt)}
Diagnose the failed execution using the frozen facts, stage-one assessment, diagnostic
bundle and read-only trace tools. Form concrete competing failure hypotheses; locate
relevant events with trace_index; inspect selected evidence with trace_query and
facts_query; mark hypotheses supported, rejected or uncertain. ... Choose REFINE to
preserve a supported direction and fix a local failure; REPLAN to redesign roles/order/
information flow; EXPLORE to change candidates or search hypotheses.
\end{promptbox}

\subsection{Cross-Round Evolution Rules}
\label{app:evolution-modes}

At the start of each self-evolution round, one of the three mode directives below is appended to both the Planner and Orchestrator prompts to steer the next round's strategy.
\begin{itemize}[leftmargin=1.5em, itemsep=1pt, topsep=3pt]
  \item \textbf{REFINE} preserves hypotheses that are already supported and fixes the specified local failure;
  \item \textbf{REPLAN} retains the accumulated facts and redesigns role decomposition, ordering, or information flow;
  \item \textbf{EXPLORE} moves to different candidate families, search hypotheses, or evidence paths.
\end{itemize}
Each new round generates both a fresh plan and a fresh orchestration script; prior-round raw traces, Python source, and natural-language plans are never passed into the next Planner's context. The Failure Report and the inherited facts thus form the only bridge between rounds, guiding a new plan rather than patching an old one. No directive follows the final permitted round. If that round is not approved, COS returns a best-effort result from the current candidate and the accumulated facts (Algorithm~\ref{alg:cos}).

\subsection{Interface Examples}
\label{app:interfaces}

The synthetic JSON samples below illustrate the shape of each interface.

\begin{promptbox}{Interface examples (synthetic)}
// PlanReviewer / CodeReviewer response
{"accepted": false,
 "critique": "Missing independent verification stage",
 "issues": ["No verifier step before candidate submission"],
 "suggested_changes": ["Add Verifier stage with the exact candidate text"]}
// Verifier response
{"accepted": true, "critique": ""}
// Fact submission
{"claim": "The page explicitly states the required month count.",
 "summary": "Direct sentence supporting the answer found on the page.",
 "source_urls": ["https://example.invalid/post"],
 "evidence_excerpt": "The relevant sentence from the page.",
 "fact_ids": []}
// EvoReflector completion assessment
{"decision": "evolve",
 "rationale": "Key numerical value lacks frozen fact support.",
 "constraints": [{"constraint": "Target page states the value",
                  "status": "unknown", "fact_ids": [],
                  "explanation": "No locatable source fact in current snapshot."}]}
\end{promptbox}

\FloatBarrier
\section{Extended Experimental Results}
\label{app:results}

\subsection{Internal Evaluation Batches}
\label{app:batches}

Table~\ref{tab:app-batches} collects every internal batch for which scoring records exist, organized by benchmark and condition. The round-ablation rows and the two completion-assessment ablation rows share the same 50 questions, whereas the first-20 and cohort-50 batches use different question selections. For xbench-2510, COS correctly answers 78 out of 100 questions, achieving an accuracy of 78\%.

\begin{table}[tbp]
  \centering
  \caption{Internal evaluation batches. Rows without a system name are COS batches. ``Score'' is end-to-end accuracy $C/N_s$ as defined in Eq.~\eqref{eq:app-acc}. Rows marked $^\ast$ give the matched-setting scores reported in Table~\ref{tab:results}.}
  \label{tab:app-batches}
  \appwidetablefont
  \setlength{\tabcolsep}{4pt}
  \begin{tabularx}{\linewidth}{@{}P{3.1cm}P{2.6cm}rrrL@{}}
    \toprule
    Batch & Condition & $N_s$ & $C$ & Score (\%) & Notes \\
    \midrule
    BrowseComp, COS$^\ast$ & All 1,266 questions & 1,266 & 1,135 & 89.65 & \\
    BrowseComp, Frontier Agent$^\ast$ & Same 1,266 questions & 1,266 & 1,105 & 87.28 & \\
    BrowseComp, DSH$^\ast$ & Same 1,266 questions & 1,266 & 1,017 & 80.33 & \\
    BrowseComp, ReAct$^\ast$ & Same 1,266 questions & 1,266 & 936 & 73.93 & \\
    \addlinespace
    BrowseComp, round cap 1 & Frozen 50 questions & 50 & 32 & 64.00 & All scored; 29 approved by host, 21 best-effort \\
    BrowseComp, round cap 3 & Same 50 questions & 50 & 36 & 72.00 & All scored; 39 approved by host, 11 best-effort \\
    BrowseComp, round cap 5 & Same 50 questions & 50 & 37 & 74.00 & All scored; 40 approved by host, 10 best-effort \\
    BrowseComp, Assessment + GT routing & Same 50 questions & 50 & 37 & 74.00 & Provided GT setting in Table~\ref{tab:solver_information}; ten tasks run concurrently \\
    BrowseComp, Assessment + script & Same 50 questions & 50 & 34 & 68.00 & Provided Script setting in Table~\ref{tab:solver_information} \\
    \addlinespace
    BrowseComp, first-20 & Separate 20 questions & 20 & 14 & 70.00 & 16 scored (judge coverage 80.00\%, valid-scored accuracy 87.50\%); 4 judge failures kept in $N_s$ \\
    BrowseComp, cohort-50 & Different 50 questions & 50 & 44 & 88.00 & \\
    \addlinespace
    xbench-2510, COS$^\ast$ & All 100 questions & 100 & 78 & 78.00 & \\
    xbench-2510, Frontier Agent$^\ast$ & Same 100 questions & 100 & 74 & 74.00 & \\
    xbench-2510, DSH$^\ast$ & Same 100 questions & 100 & 79 & 79.00 & \\
    xbench-2510, ReAct$^\ast$ & Same 100 questions & 100 & 72 & 72.00 & \\
    \addlinespace
    FSR, COS$^\ast$ & 60 questions, no web search & 60 & 32 & 53.33 & All scored by the LLM rubric judge \\
    FSR, Frontier Agent$^\ast$ & Same 60 questions & 60 & 12 & 20.00 & \\
    FSR, DSH$^\ast$ & Same 60 questions & 60 & 19 & 31.67 & \\
    FSR, ReAct$^\ast$ & Same 60 questions & 60 & 14 & 23.33 & All scored by the LLM rubric judge \\
    \addlinespace
    FSO, COS$^\ast$ & 100 questions, no web search & 100 & 87 & 87.00 & \\
    FSO, Frontier Agent$^\ast$ & Same 100 questions & 100 & 87 & 87.00 & \\
    FSO, DSH$^\ast$ & Same 100 questions & 100 & 87 & 87.00 & \\
    FSO, ReAct$^\ast$ & Same 100 questions & 100 & 85 & 85.00 & \\
    \bottomrule
  \end{tabularx}

\end{table}

\subsection{Paired Correctness Changes}
\label{app:paired}

To see how raising the round cap from 1 to 3 affects individual questions, we compare outcomes on the same 50 paired items. Of these, 28 questions are answered correctly under both caps and 10 under neither, while 8 flip from incorrect to correct and 4 flip the other way, for a net gain of 4. Relative to the 1-round cap, the 5-round cap turns 8 questions from incorrect to correct and 3 from correct to incorrect, with 29 correct and 10 incorrect under both caps.

\subsection{Resource Consumption}
\label{app:resources}

Table~\ref{tab:app-resources} reports token, call, and time consumption for the three round-ablation conditions. Moving from one round to three raises the mean token consumption per task from 2.60M to 4.51M and the mean per-task method time by 1,372\,s. Moving from three rounds to five raises the mean token consumption to 5.88M and the mean method time by another 1,109\,s. Following Eq.~\eqref{eq:app-tokens}, tokens per task average the method and judge tokens of the final valid attempt of each question, whereas method tokens exclude the judge but include four attempts that were interrupted by host failures and then rerun (one under the 3-round cap and three under the 5-round cap). This is why the method-token totals for these two caps exceed 50 times the per-task value, while for the 1-round cap, which had no rerun, the two agree at the reported precision.

\begin{table}[H]
  \centering
  \caption{Token, call, and time consumption in the round ablation.}
  \label{tab:app-resources}
  \appwidetablefont
  \setlength{\tabcolsep}{3.5pt}
  \begin{tabular}{@{}lrrrrrrr@{}}
    \toprule
    Round cap & \makecell[r]{Method\\tokens} & \makecell[r]{Judge\\tokens} & \makecell[r]{Tokens\\per task} & \makecell[r]{LLM\\calls} & \makecell[r]{Tool\\calls} & \makecell[r]{Method time\\per task (s)} & \makecell[r]{Group wall\\time (s)} \\
    \midrule
    1 (50 done) & 130.0M & 38.1K & 2.60M & 5,703 & 10,758 & 1,818.1 & 91,109 \\
    3 (50 done) & 228.6M & 40.2K & 4.51M & 9,876 & 18,213 & 3,189.7 & 162,411 \\
    5 (50 done) & 341.2M & 40.5K & 5.88M & 14,086 & 24,277 & 4,299.0 & 181,415 \\
    \bottomrule
  \end{tabular}

  \apptablenote{Columns follow Eq.~\eqref{eq:app-tokens}. Method tokens cover all COS roles over all attempts, including reruns after host interruptions, and exclude the judge; tokens per task average the method and judge tokens of the final valid attempt of each question. LLM calls are the API calls in the logs over all attempts, including reruns after host interruptions, retried calls, and the judge call of each question; tool calls are counted by the framework over the final valid attempt of each question.}
\end{table}

\subsection{Evolution Process and Terminal States}
\label{app:terminal}

Table~\ref{tab:app-terminal} shows how many rounds tasks actually used under each cap, together with terminal states and round-level failures. Under the 3-round cap, 26 of 50 tasks were approved in the first round and 16 used all three rounds. Under the 5-round cap, 23 of 50 tasks finished in the first round and 12 used all five. Of the approved answers, 28 of 29, 32 of 39, and 35 of 40 are correct under the 1-, 3-, and 5-round caps, respectively, so 1, 7, and 5 approved answers are wrong. Conversely, 4, 4, and 2 of the answers returned as best-effort results are correct.

\begin{table}[H]
  \centering
  \caption{Rounds used, terminal states, and round-level failures. ``$k\times n$'' denotes $k$ tasks that used $n$ rounds. Numbers in parentheses count the answers that the benchmark judge scored as correct.}
  \label{tab:app-terminal}
  \appwidetablefont
  \begin{tabularx}{\linewidth}{@{}lP{3.7cm}rP{3.4cm}L@{}}
    \toprule
    Cap & Rounds used & Extra rounds & Terminal state & Round-level failures \\
    \midrule
    1 & 50$\times$1 & 0 & 29 approved (28 correct), 21 best-effort (4 correct) & 0 generation, 0 execution \\
    3 & 26$\times$1, 8$\times$2, 16$\times$3 & 40 & 39 approved (32 correct), 11 best-effort (4 correct) & 3 generation, 2 execution \\
    5 & 23$\times$1, 8$\times$2, 2$\times$3, 5$\times$4, 12$\times$5 & 75 & 40 approved (35 correct), 10 best-effort (2 correct) & 2 generation, 1 execution \\
    \bottomrule
  \end{tabularx}
\end{table}

\FloatBarrier
\section{Ablation Protocols}
\label{app:ablation}

Table~\ref{tab:app-ablations} lists the two ablations with their research questions and control variables. Both run on the same 50 BrowseComp questions.

\begin{table}[H]
  \centering
  \caption{Ablation studies and control variables.}
  \label{tab:app-ablations}
  \appwidetablefont
  \begin{tabularx}{\linewidth}{@{}P{2.8cm}LL@{}}
    \toprule
    Ablation & Research question & Control variables \\
    \midrule
    Maximum orchestration rounds & Does a larger round cap improve accuracy, and at what cost? & Same question IDs, model, data, judge, and configured tools \\
    Completion assessment and stopping & How do script-informed EvoReflector assessment and GT-assisted direct stopping affect accuracy? & Same question IDs, model, data, judge, and configured tools; the Provided GT run executed ten tasks concurrently \\
    \bottomrule
  \end{tabularx}
\end{table}

The round ablation uses the same 50 questions under all three caps, and all questions finished in every condition. Execution conditions differed across runs, limiting attribution of performance and cost differences solely to the round cap.

The completion-assessment and stopping comparison in Table~\ref{tab:solver_information} of the main text uses the same 50 questions. In the Provided Script setting, the EvoReflector assessment additionally receives the orchestration script $P^k$ executed in the assessed round. In the Provided GT setting, a separate check runs once per round and compares the candidate answer with the ground truth. Its correct/incorrect verdict directly routes the task to synthesis or failure reporting, respectively, in place of the default approval rule. Neither the EvoReflector nor the working agents receive the ground truth itself. This setting therefore changes both the stopping rule and the source of correctness feedback. Tasks in this run used at most three rounds, and ten questions ran concurrently. Both ablations hold the questions, model, judge, and configured tools fixed.

\FloatBarrier
\section{Case Study, BrowseComp Question 49}
\label{app:case}

This section traces a single task through two complete rounds, showing how self-evolution restructures the orchestration in response to the Failure Report while \texttt{FactStore} carries useful evidence across the round boundary.

\subsection{Task}

The question below is reproduced verbatim from the round-ablation data snapshot (\code{task\_id=49}).

\begin{plainbox}{BrowseComp Question 49}
A blog published between 2015 and 2017 (inclusive) uses a line from a creative writing piece about death as the title of one of its posts. The post describes the writer's anxiety following the loss of a parent. The referenced piece was written between 1999 and 2001 (inclusive) by a poet who had a life-changing experience at twelve after meeting another famous writer. By December 2005, the writer of this blog had been a physiotherapist for almost 20 years and had just completed their first novel that same year. In the blog post expressing the writer's anxiety over the loss of a parent, how many months did the author mention they had been mourning their parent?
\end{plainbox}

\begin{figure}[H]
  \centering
  \includegraphics[width=0.82\linewidth]{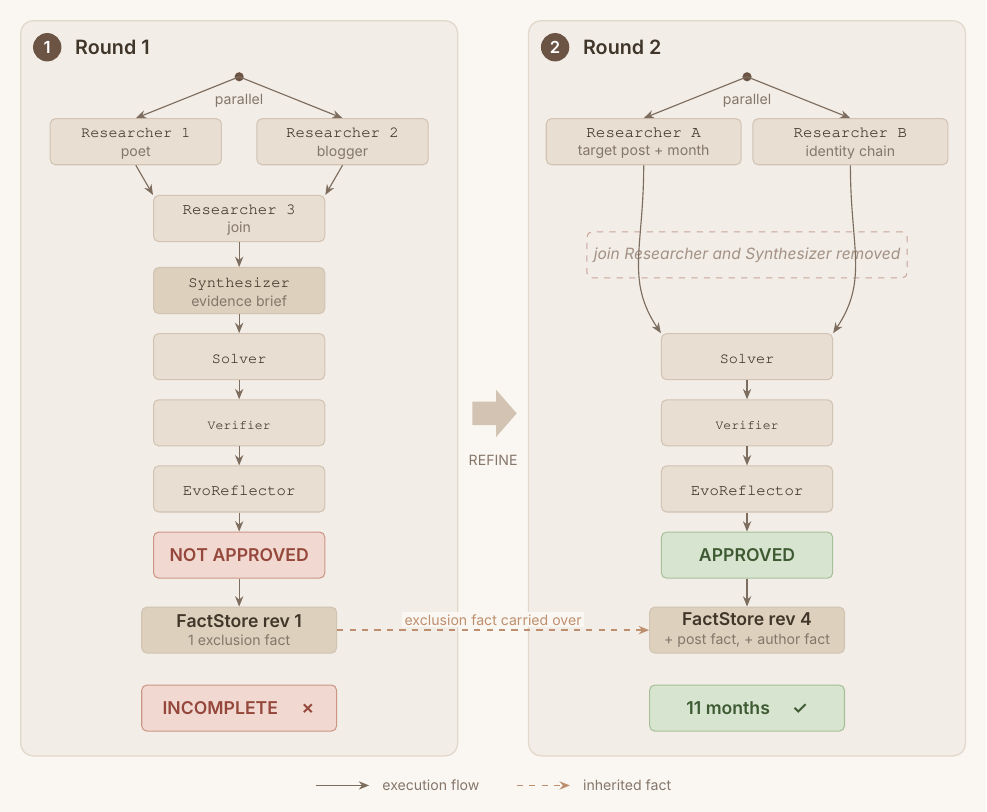}
  \caption{Orchestration of Question 49 in the two rounds. Round~1 (left) runs two parallel Researchers, a join Researcher, and an intermediate Synthesizer before the Solver, and the EvoReflector assessment identifies the incomplete candidate, so the host withholds synthesis. After a REFINE diagnosis, Round~2 (right) removes the join Researcher and the Synthesizer, so both parallel Researchers feed the Solver directly, and the round is approved. The dashed arrow marks the exclusion fact carried from \texttt{FactStore} revision~1 to revision~4.}
  \label{fig:app-q49}
\end{figure}

\begin{table}[H]
  \centering
  \caption{Question 49, execution of the two rounds.}
  \label{tab:app-q49}
  \apptablefont
  \begin{tabularx}{\linewidth}{@{}P{2.1cm}LL@{}}
    \toprule
    Dimension & Round 1 & Round 2 \\
    \midrule
    Role structure & 3 Researchers, 1 Synthesizer, 2 Solver calls, 2 Verifier calls & 2 parallel Researchers, 1 Solver, 1 Verifier \\
    Search direction & Separate poet and blogger chains, then a join & Direct post and month extraction plus identity verification \\
    Verification & Verifier found the answer in its trace, but it was not bound to the candidate or to facts & Candidate quotes ``11 months'' directly; Verifier re-checks it \\
    \texttt{FactStore} & Revision 1, Sue Wootton exclusion only & Revision 4, post fact and author profile added, exclusion kept \\
    EvoReflector decision & Not approved; synthesis withheld; candidate \textsc{incomplete} & Approved; output correct; one descriptive constraint still unknown \\
    Resource use & 3.17M tokens, 146 LLM calls, 346 tool calls, 12 jobs, 2,652.6\,s & 0.34M tokens, 34 LLM calls, 45 tool calls, 10 jobs, 448.7\,s \\
    \bottomrule
  \end{tabularx}
\end{table}

\subsection{Round 1}

\paragraph{Plan and Script.} The first-round plan runs two Researchers in parallel, one on the poet and one on the blogger, and then hands both results to a third Researcher that joins the two evidence chains and extracts the mourning duration. An intermediate Synthesizer condenses the result into an evidence brief, after which two Solver and two Verifier calls produce and check the candidate; EvidenceAgent and the terminal EvoReflector assessment and diagnosis jobs complete the pipeline. The trace directory \code{agent\_traces/evolution\_round\_01/} contains Researcher jobs 1--3, Synthesizer job 4, EvidenceAgent job 5, Solver jobs 6 and 8, and Verifier jobs 7 and 9, for 12 jobs in total once generation, fact maintenance, and terminal evaluation are included.

\paragraph{Outcome.} Although the Verifier's trace shows that it found the candidate ``11 months'' along with promising L.\,J.~Cohen / Donald Hall leads, the selected candidate remained \textsc{incomplete}, because these findings were never submitted to \texttt{FactStore}, where the EvoReflector assessment could use them. When the EvoReflector assessed the question against seven constraints, the frozen facts at revision~1 contained only an exclusion fact for Sue Wootton, so the identity-chain and numerical constraints were left unknown or unsatisfied, and the EvoReflector did not approve the round, so synthesis was withheld.

\paragraph{Diagnosis.} The diagnostic slice was seeded with the seven unresolved constraints, the candidate, Verifier, and synthesis jobs, and the one committed exclusion fact; it contained 7 jobs, 1 fact, 19 dependency edges, and up to 100 trace references, drawn from 743 raw trace records available for the round. During diagnosis, the EvoReflector issued 10 tool calls returning 58,099 characters, 9 of them within the slice and 1 expanded to round scope on the grounds that Researcher jobs 1--3, which lay outside the slice, could reveal whether the search strategy had failed or its results had simply not reached downstream roles. The resulting Failure Report attributed the breakdown to information propagation and orchestration structure, yet it also contradicted itself. It stated that the Verifier had found the blog post and the 11-month answer, while its \code{failed\_routes} field recorded that the ``research stage never located the target blog post.'' 

\subsection{Round 2}

\paragraph{Plan and Script.} Under the REFINE directive, the second-round plan drops the join Researcher and the intermediate Synthesizer and runs two Researchers in parallel instead. Researcher~A locates the target post directly and extracts the mourning-duration sentence verbatim, while Researcher~B verifies the poet/work/title-source chain and the blogger's profile. Once both return, the Solver writes a candidate from their results and the relevant fact IDs, the Verifier independently re-checks the exact candidate, and only then is the candidate assessed by the EvoReflector, with final synthesis proceeding only after EvoReflector approval. The generated script explicitly treats the first-round Cohen / Donald Hall / 11-month leads as unverified starting points and passes the existing exclusion fact ID through to avoid repeating that search.

\paragraph{Core Execution Excerpt.} The abridged Round~2 script below runs the two Researchers in parallel, asks the Solver for a candidate, and sends the exact candidate text to the Verifier. After a rejection, the Verifier critique is passed back to the Solver, with at most two attempts. The script returns the six-field proposal. Instruction strings and some context fields are omitted.

\begin{verbatim}
async def solve(ctx):
    exclusion_fact_id = "fact-38a6be816da6426fbce4f530655a60a1"
    # Instruction strings omitted. Researcher A, the Solver, and
    # the Verifier receive exclusion_fact_id in their instructions.

    res_a, res_b = await ctx.parallel(
        ctx.call("researcher", researcher_a_instruction,
                 key="research:A:target-post-mourning-months"),
        ctx.call("researcher", researcher_b_instruction,
                 key="research:B:identity-chain-title-provenance"),
    )

    candidate = None
    verdict = None
    issues = []
    critique_feedback = ""

    for attempt in range(2):
        candidate = await ctx.call(
            "solver",
            solver_base + critique_feedback,
            key="solve:candidate:" + str(attempt),
        )
        verify_instruction = (
            ...
            "CANDIDATE TO VERIFY (verbatim):\n" + str(candidate)
            + ...
        )
        verdict = await ctx.call(
            "verifier",
            verify_instruction,
            key="verify:candidate:" + str(attempt),
        )
        if (isinstance(verdict, dict)
                and verdict.get("accepted") is True):
            break
        issues.append(...)
        critique_feedback = (
            "\n\nPRIOR VERIFIER CRITIQUE TO ADDRESS ...:\n" + ...
        )

    accepted = bool(isinstance(verdict, dict)
                    and verdict.get("accepted") is True)
    if candidate is None:
        selected_candidate = "INCOMPLETE: no candidate produced"
    else:
        selected_candidate = str(candidate)
    status = ("ready" if (accepted and candidate is not None)
              else "incomplete")
    selected_verifier = (verdict if isinstance(verdict, dict)
                         else {...})
    synthesis_context = {...}

    return {
        "status": status,
        "selected_candidate": selected_candidate,
        "selected_verifier": selected_verifier,
        "facts": [],
        "issues": issues,
        "synthesis_context": synthesis_context,
    }
\end{verbatim}

\paragraph{Outcome.} Researcher~A located the post and submitted a fact with identifier \code{fact-273fa62a...}; Researcher~B confirmed the blogger profile in a fact with identifier \code{fact-77f1e006...}; and the first-round exclusion fact (\code{fact-38a6be81...}) was carried over unchanged. With \texttt{FactStore} at revision~4, the EvoReflector approved the round on the basis of the frozen facts, and the benchmark judge scored the final answer, \emph{11 months}, as correct. One descriptive constraint, that the poet met another famous writer at age 12, was still marked unknown during EvoReflector assessment, and the second-round candidate's account of it conflated two separate episodes in the poet's biography; the final answer rests on the other six constraints. Approval therefore indicates that the evidence supports the requested answer, not that every constraint has been resolved.

\subsection{Comparison}

Table~\ref{tab:app-q49} and Figure~\ref{fig:app-q49} compare the two rounds, highlighting the structural simplification, the change of search strategy, and the growth of the evidence base across the round boundary. The second round used about one ninth of the first round's tokens and about one sixth of its total job time.

The complete generated script of each round is stored in the trial artifacts, at \code{generated\/evolution\_round\_01\/solve.py} for Round~1 and at \code{generated\/evolution\_round\_02\/solve.py} for Round~2.

\FloatBarrier
\section{\texttt{FactStore} and Trace-Based Diagnosis}
\label{app:facts}

\subsection{Record Layers and Field Boundaries}

Rather than merging all intermediate information into a single undifferentiated memory, COS separates reviewed reusable facts, observable \texttt{FactFlow} events, and raw execution fragments into three related but distinct record layers. The layers are connected through shared identifiers (Fact ID, Job ID, Flow Event ID, Trace ID, and \code{trace\_refs}), so that a diagnostic query can follow a fact from its submission through its maintenance history to the raw execution context that produced it. Table~\ref{tab:app-records} lists the fields and purpose of each layer.

\begin{table}[H]
  \centering
  \caption{Record layers in \texttt{FactStore}, \texttt{FactFlow}, and \texttt{TraceStore}.}
  \label{tab:app-records}
  \appwidetablefont
  \setlength{\tabcolsep}{4pt}
  \begin{tabularx}{\linewidth}{@{}P{1.8cm}P{4.4cm}L@{}}
    \toprule
    Record & Core fields & Purpose \\
    \midrule
    Fact index & revision, fact\_id, summary, status & Lightweight directory for navigation \\
    Fact detail & id, claim, source\_urls, trace\_refs, origin\_round, updated\_round, status, conflicts\_with & Maintained claim with provenance and conflict links \\
    \texttt{FactFlow} event & event\_id, attempt\_id, round, stage, event\_type, fact\_id, source/target\_job\_id, revision & Observable submission, read, transfer, and status events \\
    Raw trace & trace\_id, round, stage, job\_id, role, event\_type, content & Searchable execution record \\
    Diagnostic slice & Seed facts and jobs, expanded nodes, edges, trace\_refs, limits, warnings & Bounded, failure-relevant retrieval priority \\
    \bottomrule
  \end{tabularx}
\end{table}

\subsection{Fact Submission and Maintenance}

When an agent calls \code{facts\_submit}, it must provide at least a \code{claim}, a \code{summary}, a list of \code{source\_urls}, and an \code{evidence\_excerpt}; the host then binds \code{job\_id}, \code{role}, \code{round}, \code{submission\_id}, and \code{trace\_ref} from the actual caller identity before forwarding the packet to the EvidenceAgent. The EvidenceAgent reviews each submission against the existing table, detecting duplicates by case-folded, whitespace-normalized full text, identifying conflicts, and proposing add, update, or delete operations, after which the host commits the transaction atomically under a new revision number. A fact is either \code{active}, a supported claim with no pending conflict, or \code{disputed}, a claim in unresolved conflict with another stored fact, in which case both facts reference each other. Deleted facts remain in the revision history together with the reason for removal, so the provenance chain is never silently broken, and deleted facts remain nodes of the dependency graph in Eq.~\eqref{eq:fact-dependencies}.

Before review, the submission module validates required fields and binds provenance to the actual caller. Maintenance operations on the same \texttt{FactStore} are serialized under a lock to prevent concurrent updates from overwriting one another. Before committing, the host validates the proposed state, including evidence references, fact statuses, and reciprocal conflict links. Identical normalized claims reuse an existing fact identifier and merge provenance. A successful state change increments the revision and records the before-and-after contents and maintenance rationale; a rejected submission leaves the store unchanged. At the end of each round, the EvidenceAgent performs another maintenance pass over the current facts and stored submissions to consolidate duplicates and review conflicts; this pass is skipped when the store is empty.

\subsection{\texttt{FactFlow} Events}

The \texttt{FactFlow} ledger is an append-only observation log maintained by the host. It records nine event types (\code{SUBMITTED}, \code{COMMITTED}, \code{REJECTED\_SUBMISSION}, \code{READ\_SUMMARY}, \code{READ\_FULL}, \code{TRANSFERRED}, \code{DISPUTED}, \code{DELETED}, and \code{UPDATED}), each carrying the attempt ID, round, runtime stage, source and target job, role, revision, and trace references. A failed write to the ledger produces a coverage warning.

\texttt{TraceStore} synchronizes available orchestration, agent execution, evidence maintenance, assessment, and synthesis records through the current round, linking them to facts and flow events through provenance references. Fact reads record the returned facts, reader, and storage revision. At job startup, stored fact identifiers appearing in the instructions are recorded as observable transfers to the target job. Fact reads during reflection are omitted from \texttt{FactFlow}, and records generated during reflection are excluded from its diagnostic query scope, keeping retrospective inspection separate from the execution being diagnosed.

\subsection{Diagnostic Slice Construction}
\label{app:slice}

When a round is not approved, the system builds a diagnostic slice, a bounded subgraph of the execution history that prioritizes the facts and jobs most likely to be relevant to the failure, before handing it to the EvoReflector diagnosis stage (Algorithm~\ref{alg:app-slice}). This stage begins its retrieval within the slice and widens the scope to the round or the full run only when it can state a concrete \code{expansion\_reason} naming the evidence it expects to find. As Table~\ref{tab:app-slice-budget} shows, all retrieval calls draw on a shared budget maintained across scope expansions, which prevents unbounded exploration.

\begin{algorithm}[H]
  \caption{Failure-Relevant Diagnostic Slice}
  \label{alg:app-slice}
  \begin{algorithmic}[1]
    \Require EvoReflector completion assessment $a$, candidate $y$, Verifier result $v$, facts $\mathcal{F}$, flow events $\mathcal{E}$, traces $\mathcal{H}$
    \Ensure seeds, nodes, edges, inclusion reasons, trace references, limits, warnings
    \State $S_F \gets$ parseable fact IDs cited by unknown or unsatisfied constraints in $a$
    \State $S_J \gets$ failed, timed-out, or canceled Jobs in the current round
    \State $S_J \gets S_J \cup$ Solver/Verifier Jobs matching $y$ and $v$ $\cup$ Synthesizer and stage-level Jobs
    \State $G \gets$ graph with edges, Job parent$\to$child, Job$\to$Fact (produced), Fact$\to$Job (read or transferred), Job$\to$Fact (state change), Fact$\leftrightarrow$Fact (\code{conflicts\_with})
    \State $V \gets \textsc{BFS}(G, S_F \cup S_J, \text{depth}=2)$, truncated to $\le 30$ facts and $\le 20$ Jobs
    \State $R \gets$ trace references of $V$, ranked by failure events, Job results, agent traces, flow aliases
    \State $R \gets$ first $\le 100$ entries of $R$
    \State \Return $(S_F, S_J, V, G[V], R)$ with inclusion reasons, limits, truncation flags, and warnings
  \end{algorithmic}
\end{algorithm}

\begin{table}[H]
  \centering
  \caption{Diagnostic slice and trace retrieval budgets.}
  \label{tab:app-slice-budget}
  \apptablefont
  \begin{tabular}{@{}lr@{\hspace{2.2em}}lr@{}}
    \toprule
    Slice resource & Limit & EvoReflector retrieval & Limit \\
    \midrule
    BFS depth & 2 & \code{trace\_index} entries per call & 30 \\
    Fact nodes & 30 & \code{trace\_query} refs per call & 5 \\
    Job nodes & 20 & \code{trace\_query} chars per record & 8,000 \\
    Trace refs & 100 & \code{trace\_query} chars per call & 20,000 \\
     & & Total calls & 12 \\
     & & Total returned chars & 60,000 \\
    \bottomrule
  \end{tabular}
\end{table}

\end{document}